\documentclass{jfm}
\usepackage{graphicx}
\usepackage{amsmath,amssymb,bm}
\usepackage[round]{natbib}
\usepackage[usenames,dvipsnames]{xcolor}
\usepackage{hyperref}
\hypersetup{colorlinks=true,linkcolor=blue,citecolor=blue,urlcolor=blue}

\newcommand{\bU}{\bm{U}}
\newcommand{\bu}{\bm{u}}
\newcommand{\bud}{\bm{u}^{\dagger}}
\newcommand{\bk}{\bm{k}}
\newcommand{\bx}{\bm{x}}
\newcommand{\bS}{\mathsfbi{S}}
\newcommand{\bA}{\mathsfbi{A}}
\newcommand{\bW}{\mathsfbi{W}}
\newcommand{\bM}{\mathsfbi{M}}
\newcommand{\be}{\bm{e}}
\newcommand{\avg}[1]{\langle #1\rangle}
\providecommand{\backsection}[2][]{\par\medskip\noindent\textbf{#1.} #2\par}

\title{Time irreversibility and the asymmetry between forward and adjoint Lyapunov vectors in wall turbulence}

\author{Hongyi Ke\aff{1} \and Qi Wang\aff{1}\corresp{\email{qwang4@sdsu.edu}}}
\affiliation{\aff{1}Department of Aerospace Engineering, San Diego State University, San Diego, CA 92182, USA}

\begin{document}
\maketitle

\begin{abstract}
In wall turbulence, an infinitesimal perturbation grows along the leading forward Lyapunov vector, at a rate set by the leading Lyapunov exponent. The leading adjoint Lyapunov vector, obtained by integrating the adjoint equations backward in time, identifies the initial perturbations to which this growth is most sensitive, and it underlies sensitivity analysis and data assimilation. We compute both in direct numerical simulations of turbulent channel flow at $Re_\tau=180$ and $590$. Although they grow at the same rate, the forward vector extends into the logarithmic region, whereas the adjoint is confined to the buffer layer, thin in the wall-normal direction and dominated by its streamwise component. We explain this asymmetry with a short-wavelength theory, tested in Kelvin-mode experiments and in the channel. Both extract energy by aligning with the compressive direction of the base-flow strain. Integrated forward in time, the wavevector of the forward vector turns toward that direction, and incompressibility prevents the vector from aligning with it; integrated backward in time, the wavevector of the adjoint turns toward the extensional direction, leaving the adjoint free to align with the compressive one. The resulting larger production per unit energy of the adjoint requires the time direction of turbulence: it disappears, together with the confinement of the adjoint, when the base flow is replaced by its time reversal. Because its larger production is balanced by a larger dissipation, the adjoint sustains the common growth rate only where the fluctuating strain is most intense, and ejections carry it toward the wall.
\end{abstract}


\section{Introduction}
\label{sec:intro}

Adjoint equations are the means by which the sensitivity of a flow to its earlier state is computed and by which that state is inferred from measurements. They supply the gradients that drive the optimal control of turbulence \citep{bewley2001dns}, the structural sensitivity of hydrodynamic instabilities \citep{giannetti2007structural,luchini2014adjoint}, and the variational data assimilation that reconstructs flow fields and scalar sources from limited observations \citep{wang2019spatial,mons2016reconstruction,wang2021state,buchta2021observation,wang2025outer}, a task that is also approached with machine-learning methods such as physics-informed neural networks, including for the reconstruction of turbulence from particle tracks \citep{molnar2022flow,du2023state,zhou2023flow,zhou2024benchmarking}, and statistical priors learned from data can be combined with the adjoint-variational approach \citep{he2026statistical}. From this observer perspective on turbulence \citep{zaki2025observer}, the adjoint field of a measurement is its domain of dependence: it identifies the earlier-in-time flow regions and disturbances that can alter the measured signal \citep{wang2022observable,wang2025domain}, and it traces the back-in-time origin of flow events such as the enhancement of skin friction and the generation of vorticity \citep{wang2022skin,xiang2025origin,du2025backintime}. In turbulence, however, the adjoint field is chaotic. It grows exponentially in backward time, which limits the time horizon over which the state can be reconstructed \citep{zaki2021limited,wang2026mitigating} and renders the sensitivity of long-time averages ill-defined unless ensemble or shadowing methods are used \citep{lea2000sensitivity,eyink2004ruelle,wang2014least,ni2017sensitivity}. Where in the flow this growing adjoint field resides therefore determines which regions can be inferred from data and where an estimation or control algorithm acts. The present work addresses this question in wall turbulence.

\begin{figure}
  \centerline{\includegraphics[width=\textwidth]{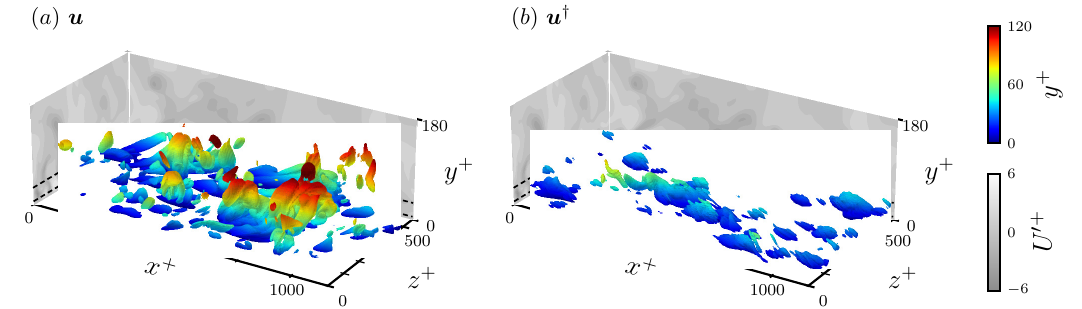}}
  \caption{Instantaneous forward ($\bu$, a) and adjoint ($\bud$, b) Lyapunov vectors in turbulent channel flow at $Re_\tau=180$ (case R180 of table~\ref{tab:cases}, full domain). The isosurfaces show $|\bu|^2$ (a) and $|\bud|^2$ (b) at four times their mean values and are colored by the height $y^+$. The back and left planes show the streamwise velocity fluctuation of the base flow, $U'^{+}$, in grayscale, and the dashed lines on these planes mark $y^+=5$ and $30$. The domain is shifted periodically in $x$ and $z$, and the mean flow is in the direction of increasing $x^+$.}
  \label{fig:isosurf}
\end{figure}

In wall turbulence, an infinitesimal perturbation to the flow state grows exponentially in time, at a rate set by the leading Lyapunov exponent. The direction that the perturbation eventually adopts is the leading forward, or covariant, Lyapunov vector \citep{ginelli2007characterizing,kuptsov2012theory}, and it describes where in the flow errors are amplified. The dual object is the leading adjoint Lyapunov vector, which is obtained by integrating the adjoint Navier--Stokes equations backward in time. It identifies the initial perturbations to which the future growth is most sensitive, and it is therefore the generic sensitivity of the future flow to the present state. The two vectors share the same exponent and are related by the forward-adjoint duality relation, yet they need not share the same spatial organization. In turbulent channel flow, they do not (figure~\ref{fig:isosurf}). The forward vector consists of streamwise-elongated structures that extend from the buffer layer well into the logarithmic region, whereas the adjoint consists of short, flat structures that remain in the buffer layer, with most of its energy below $y^+\approx 30$, where $y^+$ is the distance from the wall in viscous units. Our objective is to explain this asymmetry from the governing equations, and to test each element of the explanation in settings where it can be isolated.

The forward Lyapunov vector of channel flow has been characterized in some detail. \citet{keefe1992dimension} computed the Lyapunov spectrum at low Reynolds number and estimated the attractor dimension. \citet{nikitin2018characteristics} examined the leading vector at friction Reynolds numbers up to approximately 600. The leading exponent in viscous units was found to be $\lambda^+\approx 0.02$--$0.026$, increasing weakly with Reynolds number. The leading vector was concentrated near the wall, with scales smaller than those of the base flow. In its energy budget, the fluctuating velocity gradients of the base flow, rather than the mean shear, provided most of the production. Indeed, when the base flow was replaced by its streamwise average, the growth rate dropped by almost an order of magnitude. Along individual fluid trajectories, the finite-time Lyapunov exponents of isotropic turbulence are set by the local velocity gradient \citep{johnson2015lyapunov}. Studies of minimal Couette flow have associated the leading instability with the breakdown phase of the streak regeneration cycle \citep{inubushi2015regeneration}. These results establish that the leading forward vector is a product of the instantaneous, three-dimensional turbulence rather than of the mean profile.

The adjoint has received less attention as a Lyapunov object, although it is central to sensitivity analysis, state estimation and control. In the context of reconstructing channel flow from wall measurements, \citet{wang2022observable} computed tangent and adjoint fields and observed that the adjoint energy has a narrower support and a more concentrated peak than its tangent counterpart. They attributed this difference to the time reversal inherent in the adjoint equations, under which the roles of sweeps and ejections, which are prominent near the wall, are interchanged. More recently, the exponential growth of individual adjoint realizations in backward time, which is the dual to the classical butterfly effect, was examined by \citet{wang2026mitigating}, and preconditioning of the adjoint gradient has been proposed to counter its dominance by small scales \citep{ke2026preconditioned}. The leading adjoint vector is the object to which this growth converges, and its spatial support determines which regions of the flow can be inferred from, or controlled through, the future state.

A key challenge is that the standard explanations for the difference between direct and adjoint structures do not account for the present observations. In linear stability theory, the non-normality of the linearized operator separates direct and adjoint modes, either by the lift-up mechanism, which favors cross-stream adjoint components and streamwise direct components, or by convective non-normality, which displaces adjoint modes upstream \citep{chomaz2005global,schmid2007nonmodal,marquet2009direct}. Analyses of the linearized mean-flow operator of turbulent channel flow identify streamwise vortices as optimal inputs and streaks as outputs \citep{butler1993optimal,delalamo2006linear,pujals2009note,hwang2010linear,mckeon2010critical}. These arguments rest on the mean flow, which by itself does not sustain the Lyapunov growth \citep{nikitin2018characteristics}, and the optimal inputs that they identify, which are the counterparts of the adjoint, are dominated by the cross-stream velocity components \citep{butler1993optimal,delalamo2006linear,hwang2010linear}. As will be shown, the leading adjoint vector in the present simulations is instead dominated by its streamwise component. A second candidate explanation is kinematic: in the absence of pressure, perturbations that obey the tangent and the adjoint equations behave, respectively, like the gradient of a passive scalar and like a material line element. These two objects are known to align with different eigenvectors of the strain-rate tensor in isotropic turbulence \citep{ashurst1987alignment,lapeyre2002characterization}. However, this distinction does not on its own determine the energy production, which has the same quadratic form for both fields, and the role of pressure must be resolved.

In the present work, we first document the asymmetry in direct numerical simulations (DNS) of turbulent channel flow at $Re_\tau=\{180,590\}$, and then explain it. Beyond their different spatial support, the tangent and adjoint fields differ in how they extract energy: the adjoint is more closely aligned with the most compressive direction of the base-flow strain, and it extracts energy approximately three times faster than the forward vector, which it balances with a larger dissipation. We explain this with a short-wavelength (Kelvin-mode) theory of the tangent and adjoint equations. The wavevector of the tangent field is rotated toward the compressive direction in forward time, and since a solenoidal field is orthogonal to its wavevector, the tangent field cannot align with that direction. The wavevector of the adjoint, which is integrated backward in time, is rotated toward the extensional direction, and the adjoint is therefore free to align with the compressive one. This wavevector selection is exact. The larger production per unit energy that the adjoint obtains from it, however, requires the time direction of the turbulent base flow: it increases with the negative strain skewness of turbulence and, in the channel, it disappears when the base flow $\bU(t)$ is replaced by its time reversal, $-\bU(T-t)$. Because its larger production is accompanied by a larger dissipation, the adjoint can sustain the common growth rate only where the fluctuating strain is most intense. In the channel, both fields reside preferentially in ejections of the base flow, which carry the tangent field away from the wall and, because the adjoint is integrated backward in time, carry the adjoint toward the wall. Together, these ingredients explain the confinement of the adjoint to the buffer layer.

The explanation is tested in three ways, each designed to isolate one element. (i) Kelvin-mode experiments, in which the base flow is replaced by a velocity-gradient history along a fluid trajectory, allow the pressure to be switched off, the sign of the rotation to be flipped, and the history to be reversed in time; the histories come from a stochastic model with adjustable irreversibility and from fluid trajectories in a turbulent Kolmogorov flow. (ii) In the channel, the adjoint field is also computed for the time-reversed base flow, $\bU_R(t)=-\bU(T-t)$, where $T$ is the duration of the stored base-flow record; this test separates the elements that follow from the backward integration alone from those that require the time direction of turbulence. (iii) DNS of a Kolmogorov flow without walls, reported in the Appendix, separate the elements that require the wall from those that do not.

The rest of the paper is structured as follows. The tangent and adjoint equations, their energy budgets and the simulations are presented in \S\ref{sec:formulation}. The asymmetry between the two vectors in the channel is documented in \S\ref{sec:asymmetry}, which closes with the questions that it raises. The short-wavelength mechanism is developed in \S\ref{sec:theory}, and it is tested in Kelvin-mode experiments and in the channel in \S\ref{sec:tests}. The mechanism is then used to explain the confinement of the adjoint to the buffer layer in \S\ref{sec:confinement}. Conclusions and a discussion are provided in \S\ref{sec:conclusions}, and the comparison with a Kolmogorov flow without walls is given in Appendix~\ref{app:kolmogorov}.

\section{Forward and adjoint Lyapunov vectors of channel flow}
\label{sec:formulation}

In this section, we introduce the equations that govern the forward and adjoint Lyapunov vectors, the duality relation that connects them and their energy equations, and we describe the simulations in which they are computed.

\subsection{Equations and the forward-adjoint duality relation}
\label{sec:theory_equations}

The base flow $\bU(\bx,t)$ in a half channel of height $h$, with components $(U,V,W)$ in the streamwise ($x$), wall-normal ($y$) and spanwise ($z$) directions, is a solution of the incompressible Navier--Stokes equations with kinematic viscosity $\nu$. We write $\bA=\nabla\bU$ for its velocity-gradient tensor \citep{meneveau2011lagrangian,johnson2024multiscale}, with components $A_{ij}=\partial_j U_i$, so that $(\bu\bcdot\nabla)\bU=\bA\bu$. The tensor is split into the strain-rate tensor $\bS=(\bA+\bA^{T})/2$, with eigenvalues $s_1\ge s_2\ge s_3$ and orthonormal eigenvectors $\be_1,\be_2,\be_3$, and the rotation tensor $\bW=(\bA-\bA^{T})/2$, which acts as $\bW\bm{f}=\tfrac12\bm{\Omega}\times\bm{f}$, where $\bm{\Omega}=\nabla\times\bU$ is the base vorticity. Since $s_1+s_2+s_3=0$, $\be_1$ is the most extensional direction and $\be_3$ the most compressive one. The mean velocity profile is denoted $\overline{U}(y)$, its derivatives $\overline{U}_y$ and $\overline{U}_{yy}$, and the fluctuations of the base flow $U'=U-\overline{U}$, $V'=V$ and $W'=W$.

An infinitesimal perturbation of the base flow is described by the tangent field, that is the linearized forward field, $\bu(\bx,t)$, which obeys the linearized Navier--Stokes equations,
\begin{equation}
\partial_t\bu+(\bU\bcdot\nabla)\bu+\bA\bu=-\nabla p+\nu\nabla^2\bu,\qquad \nabla\bcdot\bu=0,
\label{eq:tangent}
\end{equation}
where $p$ is the pressure of the tangent field, which enforces $\nabla\bcdot\bu=0$, with the homogeneous form of the boundary conditions of the base flow, that is $\bu=\bm{0}$ at the wall and the linearized free-slip condition at the top boundary of the channel. With the inner product $\avg{\bm{f},\bm{g}}=\int_{\mathcal{V}}\bm{f}\bcdot\bm{g}\,\mathrm{d}\mathcal{V}$ over the flow domain $\mathcal{V}$, the adjoint of \eqref{eq:tangent} is obtained by integration by parts over the solenoidal fields that satisfy the same boundary conditions \citep{wang2022observable}. The adjoint field $\bud(\bx,t)$ is integrated backward in time from a terminal condition and obeys
\begin{equation}
-\partial_t\bud=(\bU\bcdot\nabla)\bud-\bA^{T}\bud-\nabla p^{\dagger}+\nu\nabla^2\bud,\qquad \nabla\bcdot\bud=0,
\label{eq:adjoint}
\end{equation}
where $p^{\dagger}$ is the adjoint pressure, whose sign is chosen to match the Poisson equation that we evaluate in the DNS (\S\ref{sec:theory_pressure}). The two equations differ in three respects. The advection term changes sign relative to the time derivative, so that $\bud$ is carried by $-\bU$ in its own (backward) time; the base-flow gradient enters through $\bA^{T}$ rather than $\bA$; and the viscous term is anti-dissipative in forward time, which is why \eqref{eq:adjoint} must be integrated backward.

The two fields are connected by the forward-adjoint duality relation. Adding $\avg{\partial_t\bud,\bu}$ and $\avg{\bud,\partial_t\bu}$, the advection terms combine into $-\int_{\mathcal{V}}\bU\bcdot\nabla(\bud\bcdot\bu)\,\mathrm{d}\mathcal{V}$, which vanishes because $\nabla\bcdot\bU=0$ and $\bU\bcdot\bm{n}=0$ on the boundary; the gradient terms cancel because $\avg{\bA^{T}\bud,\bu}=\avg{\bud,\bA\bu}$; the pressure terms vanish because the tangent and adjoint fields are both solenoidal with zero normal component on the boundary; and the viscous terms cancel after two integrations by parts because both fields satisfy the same homogeneous boundary conditions. Therefore,
\begin{equation}
\frac{\mathrm{d}}{\mathrm{d}t}\avg{\bud,\bu}=0
\label{eq:duality}
\end{equation}
for any solution $\bu$ of \eqref{eq:tangent} and any solution $\bud$ of \eqref{eq:adjoint}. If $\bud$ is initialized at a final time $t_1$ with $\bud(t_1)=\bm{g}$, then $\avg{\bud(t_0),\bu(t_0)}=\avg{\bm{g},\bu(t_1)}$ for every initial perturbation $\bu(t_0)$, so that $\bud(t_0)$ is the gradient of the projection of the future perturbation on $\bm{g}$ with respect to the initial perturbation. For long windows, generic tangent fields align with the leading forward Lyapunov vector, and generic adjoint fields align with the leading adjoint Lyapunov vector. The latter is thus the direction of the initial perturbations to which the future growth is most sensitive. Both vectors grow at the leading Lyapunov exponent $\lambda$, the tangent forward in time and the adjoint backward in time.

\subsection{Energy equations}
\label{sec:theory_energy}

Taking the inner product of \eqref{eq:tangent} with $\bu$, and of \eqref{eq:adjoint} with $\bud$ in backward time $\tau=-t$, gives the energy equations \citep[cf.][]{wang2022observable}
\begin{align}
\partial_t\tfrac12|\bu|^2+\nabla\bcdot\big(\bU\,\tfrac12|\bu|^2+p\,\bu-\nu\nabla\tfrac12|\bu|^2\big)&=-\bu\bcdot\bS\bu-\nu|\nabla\bu|^2,\label{eq:Eq}\\
\partial_\tau\tfrac12|\bud|^2+\nabla\bcdot\big(-\bU\,\tfrac12|\bud|^2+p^{\dagger}\bud-\nu\nabla\tfrac12|\bud|^2\big)&=-\bud\bcdot\bS\bud-\nu|\nabla\bud|^2.\label{eq:Ea}
\end{align}
The production term has the same form for both fields, and it is the only term that can change the volume-integrated energy apart from dissipation, because the rotation of the base flow does no work and the advection and pressure terms are divergences. The asymmetries lie elsewhere: the advective flux changes sign, and the pressure fluxes $p\,\bu$ and $p^{\dagger}\bud$ are generated by different source terms.

For the channel, we average \eqref{eq:Eq} and \eqref{eq:Ea} over wall-parallel planes, denoted by $\avg{\cdot}_{xz}$ (an average written without a subscript denotes, in addition, an average over time or over the ensemble of samples), and write the result for a field $\bm{f}\in\{\bu,\bud\}$ in its own direction of time as
\begin{equation}
\tfrac12\frac{\mathrm{d}E}{\mathrm{d}t}=P_m+P_f-D-\frac{\mathrm{d}\Phi}{\mathrm{d}y},
\label{eq:budget}
\end{equation}
where $E(y)=\avg{|\bm{f}|^2}_{xz}$ is the energy profile. The production is split into the production by the mean shear and the production by the fluctuating strain of the base flow,
\begin{equation}
P_m=-\overline{U}_y\avg{f_xf_y}_{xz},\qquad P_f=-\avg{\bm{f}\bcdot\bS'\bm{f}}_{xz},
\label{eq:production}
\end{equation}
where $\bS'$ is the strain-rate tensor of the base-flow fluctuations. The dissipation is $D=\nu\avg{|\nabla\bm{f}|^2}_{xz}$, and $\Phi$ is the wall-normal energy flux, which is the sum of the advective, pressure and viscous contributions in \eqref{eq:Eq} and \eqref{eq:Ea} and is given explicitly in \S\ref{sec:flux}. We refer to $P=P_m+P_f$ as the production, and to $P-D$ as the local net growth. The flux integrates to zero over the height of the channel, and for a field that grows exponentially at the rate $\lambda$ the left-hand side of \eqref{eq:budget} equals $\lambda E$. Integrating \eqref{eq:budget} over the height of the channel therefore gives
\begin{equation}
\lambda=\mathcal{P}-\mathcal{D},\qquad \mathcal{P}=\frac{\int_0^hP\,\mathrm{d}y}{\int_0^hE\,\mathrm{d}y},\qquad \mathcal{D}=\frac{\int_0^hD\,\mathrm{d}y}{\int_0^hE\,\mathrm{d}y},
\label{eq:lambda_PD}
\end{equation}
where $\mathcal{P}$ and $\mathcal{D}$ are the production and dissipation per unit energy. The same ratios are evaluated over bands of heights, or plane by plane, to characterize where each field gains and loses energy. Since the tangent and adjoint fields have the same exponent $\lambda$, \eqref{eq:lambda_PD} requires that a field with the larger production per unit energy also has the larger dissipation per unit energy, by the same amount.

\subsection{Simulations}
\label{sec:dns_setup}
\label{sec:dns_lyap}

We consider a half channel of height $h$, with a no-slip wall at $y=0$ and a free-slip, impermeable top boundary at $y=h$, periodic in the streamwise and spanwise directions and driven by a constant mean pressure gradient. Lengths and velocities are scaled by $h$ and the friction velocity $u_\tau$, the friction Reynolds number is $Re_\tau=u_\tau h/\nu$, and quantities in viscous (wall) units, scaled by $\nu/u_\tau$ and $u_\tau$, are denoted by the superscript $+$. The base flow, the tangent field and the adjoint field are computed with the GPU version of the solver LESGO \citep{albertson1999surface,calaf2010large}, which is pseudo-spectral in $x$ and $z$, uses second-order finite differences on a staggered, stretched grid in $y$, and advances in time with the second-order Adams--Bashforth scheme and a pressure projection. The cases are listed in table~\ref{tab:cases}: the main case at $Re_\tau=180$ (R180), a grid-refinement case (R180F), a case at $Re_\tau=590$ (R590), and a small domain at $Re_\tau=180$ (R180S) that tests the influence of the domain size.

\begin{table}
  \begin{center}
\def~{\hphantom{0}}
  \begin{tabular}{lccccccc}
      Case & $Re_\tau$ & $L_x\times L_z$ & $N_x\times N_z\times N_y$ & $\Delta x^+$, $\Delta z^+$ & $\Delta y^+_{\min}$, $\Delta y^+_{\max}$ & $\Delta t^+$ & $T^+$ \\[3pt]
      R180    & 180 & $2\pi\times\pi$     & $256\times128\times64$ & 4.4, 4.4 & 0.84, 4.7 & 0.009 & 1800 \\
      R180F   & 180 & $2\pi\times\pi$     & $384\times192\times96$ & 2.9, 2.9 & 0.56, 3.1 & 0.009 & 1260 \\
      R180S   & 180 & $\pi\times\pi/2$    & $128\times64\times64$  & 4.4, 4.4 & 0.84, 4.7 & 0.009 & 1730 \\
      R590    & 590 & $\pi\times\pi/2$    & $192\times192\times256$ & 9.7, 4.8 & 0.69, 3.8 & 0.030 & 1590 \\
  \end{tabular}
  \caption{Simulation parameters. $T^+$ is the duration of the averaging window of the tangent field, after the transient from the random initial condition.}
  \label{tab:cases}
  \end{center}
\end{table}

The tangent field $\bu$ was evaluated by twin integrations of the nonlinear solver, whose initial conditions differ by a random perturbation of root-mean-square amplitude $\delta=10^{-6}$ and whose symmetric difference approximates the linearized solution; the twins are re-initialized about the base trajectory every $2000$ ($Re_\tau=180$) or $1000$ ($Re_\tau=590$) time steps.
The adjoint field is computed with the exact discrete adjoint of the solver and integrated backward along the stored base trajectory; the physical $L^2$ adjoint is recovered from the transpose in the grid inner product by dividing by the local quadrature weight of the stretched grid. The duality relation \eqref{eq:duality} between the tangent and adjoint fields holds to a mean relative error of $2\times10^{-5}$ per segment at $Re_\tau=180$ and $5\times10^{-5}$ at $Re_\tau=590$.

In the larger domains, the leading Lyapunov exponents are closely spaced, so that a tangent field does not converge to a single leading direction within the integration time but remains a combination of several vectors whose exponents are close to the largest one. The number of such vectors increases with the size of the domain, which contains many dynamically independent regions \citep{keefe1992dimension}. To assess the consequence, two tangent fields and two adjoint fields were computed in each case from independent random initial conditions. In the smallest domain, R180S, the two tangent fields converge to the same direction, with a correlation exceeding $0.99$, whereas in the larger domains the correlation between them varies between approximately $0.1$ and $0.7$, although both grow at the same rate. Their wall-normal distributions of energy, however, agree to within approximately 5 percent, and we treat them as statistics of the leading unstable subspace. The leading exponent is $\lambda^+=0.020\pm0.001$ at $Re_\tau=180$, which corresponds to a Lyapunov time of approximately $50$ viscous units, and $0.024\pm0.001$ at $Re_\tau=590$; the fine grid gives $\lambda^+=0.018$. These values are consistent with those reported by \citet{nikitin2018characteristics}, and the long-time growth rate of the adjoint agrees with that of the tangent field in every case, as required by \eqref{eq:duality}. Since the adjoint has the finer structure, the quantitative budgets below are taken from R180F, and R590 is used for the Reynolds-number trends.

\section{The asymmetry between the forward and adjoint vectors}
\label{sec:asymmetry}
\label{sec:dns}

In this section, we document how the two Lyapunov vectors differ in the channel: where their energy resides, how they are oriented relative to the strain of the base flow, and how fast they gain and lose energy. The section closes with the questions that these observations raise.

\subsection{Spatial organization}
\label{sec:dns_profiles}

\begin{figure}
  \centerline{\includegraphics[width=\textwidth]{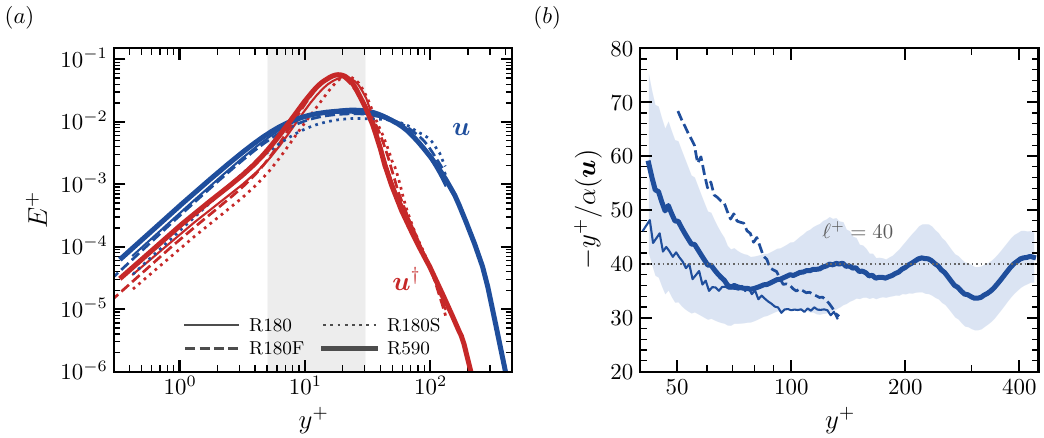}}
  \caption{Wall-normal energy profiles of the tangent and adjoint fields. (a) Energy profiles of the tangent ($\bu$, blue) and adjoint ($\bud$, red) fields in inner units, for $y\le0.75h$, in the cases R180, R180F, R180S and R590. The shaded band marks $5\le y^+\le30$. (b) The quantity $-y^+/\alpha$ of the tangent field, where $\alpha=\mathrm{d}\ln E/\mathrm{d}\ln y$ is the local slope of the energy profile, for R180, R180F and R590. The shading shows twice the standard error over time blocks at R590, and the dotted line marks the decay length $\ell^+=40$ of \eqref{eq:exp_tail}.}
  \label{fig:profiles}
\end{figure}

The instantaneous fields of figure~\ref{fig:isosurf} already show the difference. The tangent field consists of streamwise-elongated structures near the wall and of larger structures that extend into the outer region. The adjoint consists of short, flat structures that remain close to the wall. To compare the tangent and adjoint fields quantitatively, each snapshot is normalized to unit energy, $\int_0^h E\,\mathrm{d}y=1$ with $E(y)=\avg{|\bm f|^2}_{xz}$ for $\bm f\in\{\bu,\bud\}$, and the profiles are averaged in time over the converged window. In inner units, $E^+=E/Re_\tau$ is a probability density in $y^+$. The profiles are reported in figure~\ref{fig:profiles}(a). The tangent energy peaks at $y^+\approx 21$--$25$ and decays slowly into the logarithmic region, with only one third to two fifths of the energy below $y^+=30$. The adjoint energy is concentrated in the buffer layer: it peaks at $y^+\approx18$--$20$, and more than four fifths of its energy lies below $y^+=30$ on the R180F and R590 grids. Beyond $y^+\approx 30$, the adjoint energy decays by more than two decades over a distance across which the tangent energy decays by a factor of approximately three.

Both profiles scale in inner units. Between R180 and R590, the tangent energy agrees to within approximately 10 percent for $10\lesssim y^+\lesssim 80$, and the adjoint energy to within approximately 40 percent across the buffer layer, whereas the profiles plotted against $y/h$ separate entirely. The fraction of tangent energy beyond $y^+=50$ remains approximately $0.4$ at both Reynolds numbers, while the fraction beyond $y/h=0.2$ drops from approximately $0.55$ to $0.07$. The Lyapunov vectors are therefore attached to the near-wall cycle and do not populate the outer layer as the Reynolds number increases. The small domain, R180S, displaces the tangent energy away from the wall, which is consistent with the constraint that a minimal domain places on the near-wall structures \citep{jimenez1991minimal}, and it is not used in the remainder of the analysis.

The shape of the profiles is characterized by the local slope $\alpha=\mathrm{d}\ln E/\mathrm{d}\ln y$, which shows no power-law plateau for either field. For the tangent field, the ratio $-y^+/\alpha$ is instead approximately constant for $70\lesssim y^+\lesssim 400$ at $Re_\tau=590$ (figure~\ref{fig:profiles}b), which identifies an exponential decay,
\begin{equation}
  E^+(y^+)\propto \exp\left(-y^+/\ell^+\right), \qquad \ell^+\approx 40.
  \label{eq:exp_tail}
\end{equation}
The adjoint decays faster than exponentially, with $\alpha\approx -4$ to $-5.5$ for $30\lesssim y^+\lesssim 150$. The difference between the two fields is therefore not a difference in the location of a peak, but a difference in how far each can extend from the near-wall region.

The partition of energy among the velocity components is approximately independent of the Reynolds number. For the tangent field, the streamwise, wall-normal and spanwise components carry approximately 54, 20 and 26 percent of the energy, and for the adjoint 62, 17 and 21 percent. The adjoint is thus more, not less, dominated by its streamwise component, which is contrary to the expectation from the lift-up mechanism, in which the adjoint favors the cross-stream components (\S\ref{sec:intro}).

\subsection{Alignment with the strain and excess production}
\label{sec:mechanism_dns}
\label{sec:mechanism}

The rate at which a field extracts energy from the base flow depends on how it is oriented relative to the local strain. At each point, the production per unit energy of \eqref{eq:lambda_PD}, evaluated locally for a field with unit direction $\hat{\bm{e}}_f=\bm{f}/|\bm{f}|$, is
\begin{equation}
\mathcal{P}=-\hat{\bm{e}}_f\bcdot\bS\hat{\bm{e}}_f=-\sum_{i=1}^{3}s_i\cos^2\theta_i,
\label{eq:prod_cos}
\end{equation}
where $\theta_i$ is the angle between the field and the eigenvector $\be_i$. Since $\sum_i\cos^2\theta_i=1$, the production per unit energy is a weighted average of the three rates $-s_i$, with weights given by the squared projections on the eigenvectors. It is largest, $-s_3$, for a field aligned with the most compressive direction, and smallest, $-s_1$, for a field aligned with the most extensional one. We therefore project the tangent and adjoint fields at each grid point onto the eigenvectors of the local base strain, using thirty snapshots at $Re_\tau=180$ and 15 to 27 at $Re_\tau=590$.

\begin{figure}
  \centerline{\includegraphics[width=\textwidth]{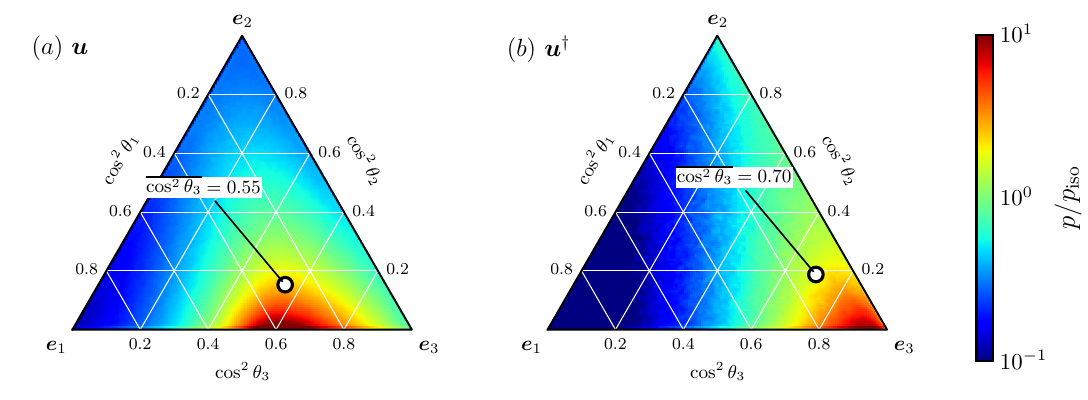}}
  \caption{Orientation of the tangent (a) and adjoint (b) fields relative to the eigenvectors $\be_1$, $\be_2$ and $\be_3$ of the base-flow strain, for $10\le y^+<40$ (R180F). The color shows the energy-weighted probability density of $(\cos^2\theta_1,\cos^2\theta_2,\cos^2\theta_3)$, normalized by that of randomly oriented fields. The circles mark the mean orientation, and the value of the mean of $\cos^2\theta_3$ is given next to each circle.}
  \label{fig:ternary}
\end{figure}

\begin{figure}
  \centerline{\includegraphics[width=\textwidth]{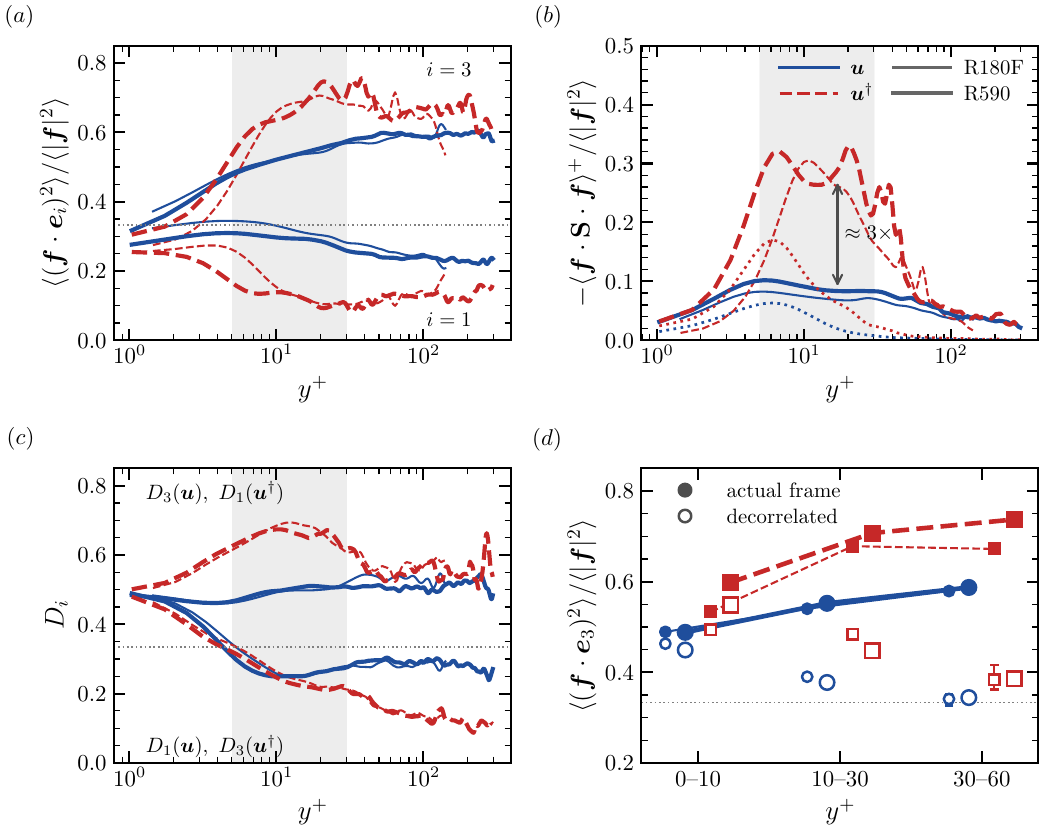}}
  \caption{Alignment of the tangent ($\bu$, blue, solid) and adjoint ($\bud$, red, dashed) fields with the base-flow strain, for R180F (thin lines) and R590 (thick lines). In panels (a)--(c), the shaded band marks $5\le y^+\le30$, and the dotted horizontal lines mark the isotropic value $1/3$. (a) Energy-weighted $\cos^2(\bm f,\be_i)$ for $i=3$ (upper group of curves) and $i=1$ (lower group). (b) Production per unit energy in wall units; the dotted line shows the part due to the mean shear at $Re_\tau=590$. (c) Gradient anisotropy $D_i$, the fraction of the mean-square gradient of the field along $\be_i$ \eqref{eq:Di}; the upper group shows $D_3(\bu)$ and $D_1(\bud)$, and the lower group $D_1(\bu)$ and $D_3(\bud)$. (d) $\cos^2(\bm f,\be_3)$ in three wall-normal bands, for R180F (small symbols, thin lines) and R590 (large symbols, thick lines), computed with the strain frame of the same base flow (filled symbols) and with that of decorrelated base flows (open symbols). The open symbols show the mean and range over three decorrelated frames, obtained by a spatial shift, by a time lag of approximately $108$ (R180F) and $177$ (R590) viscous units, and by both.}
  \label{fig:alignment}
\end{figure}

Figure~\ref{fig:ternary} shows the pointwise distribution of the three squared projections in the buffer layer. The tangent and adjoint fields both lean toward the compressive eigenvector $\be_3$, but in different ways. The tangent field is concentrated along the edge of the triangle between $\be_1$ and $\be_3$, that is, in the plane of the extensional and compressive directions. The adjoint is concentrated near the vertex $\be_3$, and it largely avoids the extensional direction. The wall-normal variation of the averages is reported in figure~\ref{fig:alignment}(a). Both fields prefer the compressive direction over the extensional one, and both depart from the isotropic value of one third. The adjoint, however, is substantially better aligned: across $10\lesssim y^+\lesssim 60$, $\cos^2(\bud,\be_3)\approx0.70$ whereas $\cos^2(\bu,\be_3)\approx 0.55$, and the alignment of the adjoint with the extensional direction is reduced to approximately $0.1$.

The corresponding production per unit energy, $-\avg{\bm f\bcdot\bS\bm f}/\avg{|\bm f|^2}$, is reported in figure~\ref{fig:alignment}(b). In the buffer layer, the adjoint extracts energy from the base flow at approximately three times the rate of the tangent field, and approximately 80 percent of this production is due to the fluctuating strain, $P_f$, rather than the mean shear. The production by the fluctuating strain vanishes on average for a field that is uncorrelated with the instantaneous base flow, so it is a direct measure of the dynamical alignment, free of any contribution from the geometry of the mean shear. Beyond $y^+\approx 60$, the two rates become comparable. In what follows, we refer to the larger production per unit energy of the adjoint, at the same growth rate, as its excess production. These values are the same at both Reynolds numbers and on both grids at $Re_\tau=180$, and they are converged: when the snapshots are split into two interleaved halves, the buffer-layer values of $\cos^2(\bm f,\be_3)$ differ by less than $0.005$ and the production per unit energy by less than 3 percent. The pointwise distributions of figure~\ref{fig:ternary} are also the same at $Re_\tau=590$, where the buffer-layer means of $\cos^2\theta_3$ are $0.56$ for the tangent field and $0.71$ for the adjoint, against $0.55$ and $0.70$ for R180F, and the two halves of the snapshots differ by less than $0.002$.

Part of the alignment is geometric rather than dynamical: near the wall, the mean shear fixes the strain frame and the fields are anisotropic, so that a field with the same structure but no dynamical connection to the base flow would also be aligned. To separate the two contributions, we repeat the projection with the strain frame of a decorrelated base flow, obtained by shifting the base flow by half the domain in $x$ and $z$, by taking it more than $100$ viscous time units later, or both (figure~\ref{fig:alignment}d). Below $y^+=10$, the alignment of both fields is reproduced by the decorrelated frame and is therefore geometric. In the buffer layer, the decorrelated frame yields $\cos^2(\bu,\be_3)\approx0.39$ and $\cos^2(\bud,\be_3)\approx0.48$ at $Re_\tau=180$, against $0.54$ and $0.68$ with the actual frame, and $0.38$ and $0.45$ at $Re_\tau=590$, against $0.55$ and $0.71$, and above $y^+=30$ it is close to the isotropic value for both fields. The dynamical alignment is therefore present for both fields and is larger for the adjoint.

\subsection{High production, high dissipation}
\label{sec:dns_budgets}

Since the two fields grow at the same rate, \eqref{eq:lambda_PD} requires the excess production of the adjoint to be balanced by an excess dissipation. The energy budgets show where this balance is struck. The plane-averaged budgets \eqref{eq:budget}, integrated over the bands $y^+<10$, $10$--$30$, $30$--$60$ and $>60$, close to within the statistical uncertainty for the tangent and adjoint fields and at both Reynolds numbers; the uncertainty is larger for the adjoint, whose production and dissipation nearly cancel.

The tangent field grows wherever it resides: beyond $y^+=60$, approximately three quarters of the growth of its energy is produced locally, and transport from the buffer layer supplies the remainder. Its production is dominated by the fluctuating strain, which accounts for approximately 85 percent of the total, in agreement with \citet{nikitin2018characteristics}. The adjoint grows almost exclusively in the buffer layer, where its production and dissipation per unit energy exceed those of the tangent field by factors of approximately $3$--$3.5$ and $4$--$4.5$, respectively, and nearly cancel. The adjoint is therefore a field of high production and high dissipation, whose difference leaves the same net growth as that of the tangent field.

\subsection{Questions raised by the asymmetry}
\label{sec:questions}

These observations are surprising. The two fields obey equations with the same production term and grow at the same exponent. Moreover, for any time window and any fluid trajectory, their propagators are transposes of one another and therefore have the same singular values, so that any argument based on a trajectory-local growth rate, such as the scaling of the local Lyapunov rate with the mean shear or with the local fluctuating strain, yields identical rates for the tangent and adjoint fields at every height. Nor does the mean shear explain the difference: the mean flow does not sustain the Lyapunov growth, most of the production of both fields is due to the fluctuating strain, and the adjoint is dominated by its streamwise rather than its cross-stream components. Two questions therefore remain. First, why is the adjoint the better aligned of the two fields, with the larger production and dissipation per unit energy? Secondly, why does a field that extracts energy faster occupy less of the channel? The first question is answered in \S\S\ref{sec:theory} and \ref{sec:tests}, and the second in \S\ref{sec:confinement}.

\section{A short-wavelength mechanism}
\label{sec:theory}

In this section, we answer the first question of \S\ref{sec:questions}: why the adjoint is better aligned with the compressive direction of the strain than the tangent field. We first write the two equations in a form that shows which geometric object each field is, and then analyze them in the short-wavelength limit, where they reduce to ordinary differential equations along fluid trajectories. The answer involves the solenoidal constraint, the opposite directions of integration of the tangent and adjoint fields, and, for the energy that each field extracts, the time irreversibility of turbulence.

\subsection{Kinematic interpretation}
\label{sec:theory_kinematics}

The structure of \eqref{eq:tangent} and \eqref{eq:adjoint} becomes transparent when the two fields are regarded as different geometric objects. A vector field, such as a material line element $\delta\bx$, is transported by the flow so that it is stretched along with the fluid, $\mathrm{D}\delta\bx/\mathrm{D}t=\bA\,\delta\bx$. A covector field, such as the gradient of a passive scalar $\nabla c$, is transported so that its contraction with every material line element is preserved, $\mathrm{D}\nabla c/\mathrm{D}t=-\bA^{T}\nabla c$, which ensures that $\delta c=\nabla c\bcdot\delta\bx$ is conserved along the motion. The rate of change of a field that is carried in either of these two ways, measured relative to that transport, is its Lie derivative along $\bU$: for a vector field $\bm{f}$ it is $\mathcal{L}_{\bU}\bm{f}=\partial_t\bm{f}+(\bU\bcdot\nabla)\bm{f}-\bA\bm{f}$, and for a covector it is $\partial_t\bm{f}+(\bU\bcdot\nabla)\bm{f}+\bA^{T}\bm{f}$. A vanishing Lie derivative means that the field is frozen into the flow as a line element or as a gradient, respectively. The flat operator, $\bm{f}\mapsto\bm{f}^{\flat}$, converts a vector into a covector by lowering its index with the metric. In Cartesian coordinates with the $L^2$ metric, $\bm{f}^{\flat}$ has the same components as $\bm{f}$, but it is transported by the covector rule; we use the notation only to indicate which rule applies.

With the identity $\bA\bm{f}=\bA^{T}\bm{f}+\bm{\Omega}\times\bm{f}$, \eqref{eq:tangent} and \eqref{eq:adjoint} can be written, both in physical time, as
\begin{align}
\underbrace{\partial_t\bu+(\bU\bcdot\nabla)\bu+\bA^{T}\bu}_{\mathcal{L}_{\bU}\bu^{\flat}}&=\bu\times\bm{\Omega}-\nabla p+\nu\nabla^2\bu,\label{eq:q_lie}\\
\underbrace{\partial_t\bud+(\bU\bcdot\nabla)\bud-\bA\bud}_{\mathcal{L}_{\bU}\bud}&=\bud\times\bm{\Omega}+\nabla p^{\dagger}-\nu\nabla^2\bud.\label{eq:a_lie}
\end{align}
Hence, with pressure, viscosity and the terms on the right-hand side omitted, the tangent field is transported as a scalar gradient forward in time and the adjoint field is transported as a material line element backward in time. The tangent and adjoint fields are, in addition, both forced by the same linearized Lamb term $\bm{f}\times\bm{\Omega}$, which is energy-neutral since $\bm{f}\bcdot(\bm{f}\times\bm{\Omega})=0$, and both are projected onto solenoidal fields by their pressures. The duality relation \eqref{eq:duality} is then the contraction of a vector with a covector, which is invariant under the transport. Note that this assignment is the reverse of the intuition that the tangent field is a material line element: it is the adjoint that is transported as a vector. The interpretation of the inviscid equations through Lie derivatives and their invariants is classical \citep{arnold1998topological,besse2017geometric}, and the assignment has a counterpart for vorticity: in the stochastic Lagrangian description of \citet{eyink2020stochastic}, vorticity is transported as a material line element, and \citet{xiang2025origin} showed that the adjoint of the vorticity equation is transported backward in time as a material area element, which is the corresponding covector density.

The same identity yields the form that is natural for each field in its own direction of integration. Writing $\tau=-t$ for the adjoint, the stretching terms become
\begin{equation}
\partial_t\bu+(\bU\bcdot\nabla)\bu=-(\bS+\bW)\bu+\cdots,\qquad
\partial_\tau\bud-(\bU\bcdot\nabla)\bud=-(\bS-\bW)\bud+\cdots,
\label{eq:own_time}
\end{equation}
so that the strain acts identically on both fields in their own time, whereas the rotation acts with opposite signs and on a base flow that is traversed in opposite directions.

\subsection{Kelvin modes}
\label{sec:theory_wkb}

We consider perturbations whose length scale is small compared with that of the base-flow gradient. In this short-wavelength, or Wentzel--Kramers--Brillouin (WKB), limit, the base flow is locally linear along a trajectory, $\bU\approx\bA(t)\bx$ in a frame that moves with the fluid particle, and the perturbations can be sought as Kelvin modes,
\begin{equation}
\bm{f}(\bx,t)=\hat{\bm{f}}(t)\,\exp\big(\mathrm{i}\bk(t)\bcdot\bx\big),
\label{eq:kelvin_mode}
\end{equation}
which are exact solutions of the linear equations in a linear flow and the leading-order WKB solutions along each trajectory of a general flow \citep{craik1986evolution,bayly1986three,lifschitz1991local}.

The wavevector follows from the advection term. Substituting \eqref{eq:kelvin_mode} into \eqref{eq:tangent} with $\bU=\bA\bx$, the term $(\bU\bcdot\nabla)\bm{f}$ produces $\mathrm{i}(\bA\bx\bcdot\bk)\bm{f}$, which is cancelled by the time derivative of the phase if
\begin{equation}
\frac{\mathrm{d}\bk}{\mathrm{d}t}=-\bA^{T}\bk.
\label{eq:wavevector}
\end{equation}
The same substitution in \eqref{eq:adjoint} gives the same equation, since both fields are advected by $+\bU$ in physical time. The wavevector is thus a property of the trajectory rather than of the field: it is transported in the same way as the gradient of a passive scalar, and the two fields differ only in the direction in which they are integrated along it.

The amplitudes follow from the remaining terms, with the pressure determined by the solenoidal condition $\bk\bcdot\hat{\bm{f}}=0$, which must hold at all times. For the tangent field, the stretching term $-\bA\hat{\bu}$ and the rotation of $\bk$ both change $\bk\bcdot\hat{\bu}$, at a combined rate of $-2\bk\bcdot\bA\hat{\bu}$, and the pressure removes this change. For the adjoint, the rotation of $\bk$ contributes $-\bk\bcdot\bA\hat{\bu}^{\dagger}$ and the stretching term $\bA^{T}\hat{\bu}^{\dagger}$ contributes $+\bk\bcdot\bA^{T}\hat{\bu}^{\dagger}$, so that only the antisymmetric part of $\bA$ remains. The amplitude equations are therefore
\begin{equation}
\frac{\mathrm{d}\hat{\bu}}{\mathrm{d}t}=-\bA\hat{\bu}+\frac{2\bk(\bk\bcdot\bA\hat{\bu})}{|\bk|^2}-\nu|\bk|^2\hat{\bu},\qquad
\frac{\mathrm{d}\hat{\bu}^{\dagger}}{\mathrm{d}t}=\bA^{T}\hat{\bu}^{\dagger}+\frac{2\bk(\bk\bcdot\bW\hat{\bu}^{\dagger})}{|\bk|^2}+\nu|\bk|^2\hat{\bu}^{\dagger},
\label{eq:kelvin}
\end{equation}
the second being integrated backward in $t$. If $\bM(t_1,t_0)$ denotes the propagator of $\hat{\bu}$ from the plane normal to $\bk(t_0)$ to the plane normal to $\bk(t_1)$, the propagator of $\hat{\bu}^{\dagger}$ from $t_1$ back to $t_0$ is $\bM(t_1,t_0)^{T}$, which is the duality relation \eqref{eq:duality} applied mode by mode. Note also that the adjoint Kelvin pressure is proportional to $\bk\bcdot\bW\hat{\bu}^{\dagger}$, so that it vanishes in an irrotational strain, whereas the tangent pressure does not; this difference reappears in the channel in \S\ref{sec:theory_pressure}.

\subsection{The production available to a solenoidal field}
\label{sec:theory_bound}

Taking the inner product of \eqref{eq:kelvin} with $\hat{\bm{f}}$, the pressure and the rotation drop out, and the energy of a mode evolves, in its own direction of time, as
\begin{equation}
\frac{1}{2|\hat{\bm{f}}|^2}\frac{\mathrm{d}|\hat{\bm{f}}|^2}{\mathrm{d}t}=\mathcal{P}-\nu|\bk|^2,
\label{eq:mode_energy}
\end{equation}
where $\mathcal{P}$ is the production per unit energy \eqref{eq:prod_cos}. Without a constraint, a field therefore gains energy fastest when it is aligned with the most compressive direction of the strain, and the alignment of figure~\ref{fig:ternary} translates directly into a larger production per unit energy of the adjoint.

\begin{figure}
  \centerline{\includegraphics[width=\textwidth]{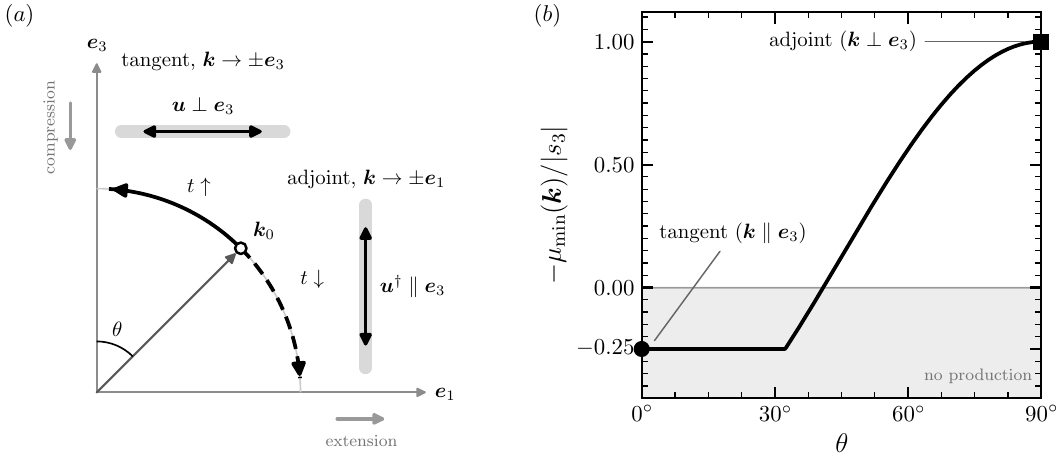}}
  \caption{Short-wavelength picture for a steady strain with eigenvalues proportional to $(3,1,-4)$. (a) Wavevector trajectories in the $(\be_1,\be_3)$ plane, starting from $\bk_0$, forward in time (solid, $\bu$) and backward in time (dashed, $\bud$). The gray bars mark the plane normal to the final wavevector, and the double arrows mark the direction of largest production within that plane. (b) Largest production per unit energy of a solenoidal mode, $-\mu_{\min}(\bk)$, normalized by $-s_3$, as a function of the angle $\theta$ between $\bk$ and $\be_3$. The dotted line marks $s_2/s_3$, and the symbols mark the end points of the trajectories in (a).}
  \label{fig:theory}
\end{figure}

A solenoidal mode, however, is restricted to the plane normal to its wavevector. Within that plane, the largest production is $-\mu_{\min}(\bk)$, where $\mu_{\min}(\bk)$ is the smallest eigenvalue of $\bS$ restricted to the plane normal to $\bk$. By the interlacing of the eigenvalues of a symmetric matrix and of its restrictions, $s_3\le\mu_{\min}(\bk)\le s_2$. The upper bound $-s_3$ is attained only if the plane contains $\be_3$, that is if $\bk\perp\be_3$. At the other extreme, if $\bk\parallel\be_3$, the plane is spanned by $\be_1$ and $\be_2$, and the largest production is $-s_2$, which is non-positive whenever $s_2\ge0$, as is typical in turbulence. The production available to a solenoidal field is therefore set by the direction of its wavevector, as illustrated in figure~\ref{fig:theory}(b): a field whose wavevector lies along the compressive direction cannot align with that direction and cannot extract energy from the strain, whereas a field whose wavevector is normal to it can.

\subsection{Wavevector selection}
\label{sec:theory_selection}

The direction of the wavevector that each field adopts is set by the direction of integration. To make this explicit, we consider a steady pure strain, $\bA=\bS$ with $s_1>s_2>s_3$, and set $\nu=0$. Integrated forward in time, the solution of \eqref{eq:wavevector} is $\bk(t)=\mathrm{e}^{-\bS t}\bk_0$, where $\bk_0$ is the initial wavevector, whose component along $\be_3$ grows as $\mathrm{e}^{-s_3t}$ and dominates the others. The wavevector of the tangent field therefore turns toward $\pm\be_3$ for every initial wavevector that is not exactly normal to $\be_3$ (figure~\ref{fig:theory}a). By the argument of \S\ref{sec:theory_bound}, the tangent field is then confined to the plane of $\be_1$ and $\be_2$, and its growth rate is at most $-s_2$, which is a decay when $s_2>0$. The rate $-s_3$ is attained only by modes whose wavevector remains normal to $\be_3$; along these modes $|\bk|$ decreases, so the optimal tangent mode moves to larger scales.

The adjoint is integrated backward. In its own time $\tau=-t$, its wavevector is $\bk(\tau)=\mathrm{e}^{\bS\tau}\bk_T$, where $\bk_T$ is its value at the time $T$ at which the backward integration starts, whose component along $\be_1$ grows as $\mathrm{e}^{s_1\tau}$. The wavevector of the adjoint therefore turns toward $\pm\be_1$, and $|\bk|$ grows as $\mathrm{e}^{s_1\tau}$. Since the adjoint is orthogonal to its wavevector, it lies in the plane of $\be_2$ and $\be_3$, which contains the compressive direction. With $\bW=\bm{0}$, the mode $\hat{\bu}^{\dagger}=\be_3$ with $\bk\perp\be_3$ is an exact solution of \eqref{eq:kelvin}, because $\bk\bcdot\bS\be_3=s_3\bk\bcdot\be_3=0$, and it grows at the rate $-s_3$. Generic adjoint modes thus align with $\be_3$ and attain the largest production allowed by the strain. Their wavenumber, however, increases in their own time, and with it the dissipation rate $\nu|\bk|^2$, which grows as $\mathrm{e}^{2s_1\tau}$. The larger production of the adjoint is therefore accompanied by a larger dissipation, as observed in \S\ref{sec:dns_budgets}. For $\nu>0$, the dissipation eventually exceeds the production $-s_3$, so that the selection operates only over a finite time of a few strain times.

The two fields also differ in scale. Over a window $[0,T]$, the adjoint is observed at the start of the window and the tangent field at its end, and the wavenumbers at the two ends of a trajectory are related by $\bk(0)=\mathrm{e}^{\bS T}\bk(T)$. For the optimal pair, $\bk(T)\perp\be_3$, so that $|\bk(0)|\ge\mathrm{e}^{s_2T}|\bk(T)|$, and the adjoint is the smaller-scale field when $s_2>0$.

In summary, forward integration steepens gradients along the compressive direction, and backward integration steepens them along the extensional direction, in the same way that a passive scalar forms sheets normal to $\be_3$, while its time-reversed counterpart forms sheets normal to $\be_1$. Since a solenoidal field is always orthogonal to the direction in which it varies fastest, the tangent field is excluded from the direction of largest production, and the adjoint is not. We refer to this mechanism as wavevector selection. It resolves the apparent paradox of \S\ref{sec:questions}. The optimal pair of the tangent and adjoint fields describes a single growth event, which starts from the adjoint state at $t_0$ and ends at the tangent state at $t_1$, and the two fields have the same growth over the event. The instantaneous production and dissipation per unit energy, which enter the local energy balances \eqref{eq:Eq} and \eqref{eq:Ea}, can nevertheless differ between the two ends of the event, and the wavevector selection makes the production larger at the end where the adjoint is observed.

The wavevector selection can be measured in a resolved flow through the gradient anisotropy in the local strain frame,
\begin{equation}
  D_i(\bm f)=\frac{\avg{|(\be_i\bcdot\nabla)\bm f|^2}}{\avg{|\nabla\bm f|^2}}, \qquad i=1,2,3,
  \label{eq:Di}
\end{equation}
which is the fraction of the mean-square gradient of a field $\bm f$ along $\be_i$. It sums to unity and equals one third for an isotropic field. The selection predicts that $D_3$ is the largest component for the tangent field and $D_1$ for the adjoint.

\subsection{Turbulent strain and the direction of time}
\label{sec:theory_turbulence}
\label{sec:theory_rotation}
\label{sec:theory_singular}

In turbulence, the strain eigenframe rotates and its eigenvalues fluctuate. The rotation of the wavevector toward $\be_3$ forward in time and toward $\be_1$ backward in time nevertheless persists, since it is a property of \eqref{eq:wavevector} along any trajectory and does not depend on the statistics of the base flow. How much production each field derives from it, however, depends on how the strain evolves along the trajectory, and this evolution is not symmetric in time.

The simplest measure of this asymmetry is the strain skewness, $\avg{\mathrm{tr}\,\bS^3}=3\avg{s_1s_2s_3}$, which is negative in turbulence: a typical strain has two extensional directions and one strongly compressive one, $s_2>0$. The skewness is directly related to the production of strain and vorticity. In homogeneous turbulence, $\avg{\mathrm{tr}\,\bS^3}=-\tfrac34\avg{\bm{\Omega}\bcdot\bS\bm{\Omega}}$ \citep{betchov1956inequality}, so that its negative sign expresses the net stretching of vorticity and the net production of strain, which sustain the transfer of energy to small scales \citep{tsinober2009informal,johnson2020energy}. These are signatures of the time irreversibility of turbulence. Consider the time-reversed base flow, $\bU_R(t)=-\bU(T-t)$, in which the stored fields are taken in the reverse order and with the opposite sign. The sign change is required because velocity is the rate of change of position: in a flow that is run backward, each fluid particle retraces its path in the opposite direction. Along each trajectory, the velocity gradient becomes $\bA_R(t)=-\bA(T-t)$, the strain changes sign, and so does its skewness. The reversed flow has the same instantaneous strain magnitudes, but its gradients amplify the strain and the vorticity in the reverse order of events, as a turbulent flow played backward would \citep[cf.][]{xu2014flight}. The reversed flow is not a solution of the Navier--Stokes equations, because the transformation reverses the sign of the viscous term relative to the other terms, but its tangent and adjoint equations are well defined and satisfy the duality relation.

The analysis therefore leads to the hypothesis that the larger strain alignment and production per unit energy of the adjoint Lyapunov vector result from the wavevector selection, combined with the time irreversibility of the turbulent strain. The other difference between the two equations, the opposite sign of the rotation in \eqref{eq:own_time}, does not favor either field: in uniform shear, with $\mathsfbi{M}=\mathrm{diag}(1,-1)$ in the $(\be_1,\be_3)$ plane, $\mathsfbi{M}\bA\mathsfbi{M}=\bA^{T}$, so the direct and adjoint operators are mirror images with the same growth rate and the same angle to $\be_3$ \citep[cf.][]{farrell1993optimal}. The hypothesis has three testable consequences: the excess production should vanish without pressure, and hence without the solenoidal constraint; the wavevector selection should survive the replacement of $\bU$ by $\bU_R$; and the excess production should change with the sign of the strain skewness. These are tested in \S\ref{sec:tests}.

\section{Tests of the mechanism}
\label{sec:tests}

The hypothesis of \S\ref{sec:theory_turbulence} is tested in three steps. Kelvin-mode experiments along turbulent gradient histories test whether the excess production requires the pressure, whether it depends on the sign of the rotation, and whether it depends on the time direction of the history. The base flow of the channel is then reversed in time, which separates the parts of the asymmetry that follow from the backward integration alone from those that require the time direction of turbulence. Finally, the channel is examined for the signatures of the wavevector selection in the scales of the resolved fields.

\subsection{Kelvin modes along turbulent gradient histories}
\label{sec:toy}
\label{sec:toy_stochastic}

In the simulations, neither the pressure nor the time direction of the base flow can be switched off. In Kelvin-mode experiments, both can: the pressure terms in \eqref{eq:kelvin} can be removed, the sign of $\bW$ can be reversed at fixed $\bS$, and the gradient history can be replaced by its time reversal. The base flow is locally linear, $\bU=\bA(t)\bx$, and the modes obey \eqref{eq:wavevector} and \eqref{eq:kelvin}. Statistics over an ensemble of modes are weighted by the energy of each mode, which matches the energy weighting of the DNS statistics.

A Kelvin-mode experiment requires a history of the velocity gradient $\bA(t)$ along a fluid trajectory. For the present purpose, the history must have two properties. It should reproduce the statistics of the velocity gradient in turbulence, including the negative strain skewness that signals the irreversibility of the base flow (\S\ref{sec:theory_turbulence}), and it should allow this irreversibility to be changed while the other statistics are held approximately fixed, so that its effect on the tangent and adjoint fields can be isolated. Lagrangian histories from the channel do not satisfy the second requirement, and they are also unsuited to a local test, because a particle that moves across the buffer layer samples gradient statistics that change by an order of magnitude with height, so that a reversed history would mix this inhomogeneity with the time direction. We therefore use two sources of histories in homogeneous turbulence: a stochastic model in which the irreversibility can be adjusted, and the recorded histories of fluid particles in a turbulent flow.

The model is based on the evolution equation of the velocity gradient along a fluid trajectory, which follows from the gradient of the Navier--Stokes equations \citep{meneveau2011lagrangian,johnson2024multiscale},
\begin{equation}
\frac{\mathrm{d}\bA}{\mathrm{d}t}=-\bA^2-\mathsfbi{H}+\nu\nabla^2\bA,
\label{eq:velgrad}
\end{equation}
where $\mathsfbi{H}=\nabla\nabla p$ is the Hessian of the pressure of the base flow. The first term, the self-amplification of the gradient, is local: it steepens compressive strain and stretches vorticity, and it is responsible for the negative strain skewness of turbulence. Retained alone, it drives the gradient to infinity in a finite time. The pressure Hessian and the viscous term counteract this growth, but they depend on the flow in a neighborhood of the particle and must be modelled to obtain a closed equation for $\bA$ along a single trajectory. The recent-fluid-deformation (RFD) model of \citet{chevillard2006lagrangian} provides such a closure. It assumes that, over the most recent Kolmogorov time, the fluid element was deformed from a state in which these two terms were isotropic; the deformation is measured by the Cauchy--Green tensor $\mathsfbi{C}$ of the element, which also describes the energy cascade in a Lagrangian frame \citep{ballouz2020temporal}, and it maps the isotropic terms to anisotropic ones in the present configuration \citep[see also][]{johnson2016closure}. With time scaled by the integral time $T_L$ and with a random forcing that represents the action of the large scales, the model reads
\begin{equation}
\mathrm{d}\bA=\Big[\beta\Big(-\bA^2+\frac{\mathrm{tr}(\bA^2)}{\mathrm{tr}(\mathsfbi{C}^{-1})}\,\mathsfbi{C}^{-1}\Big)-\frac{\mathrm{tr}(\mathsfbi{C}^{-1})}{3}\,\bA\Big]\mathrm{d}t+\mathrm{d}\mathsfbi{B},\qquad
\mathsfbi{C}=\mathrm{e}^{\tau_m\bA}\,\mathrm{e}^{\tau_m\bA^{T}},
\label{eq:rfd}
\end{equation}
where $\tau_m=\tau_\eta/T_L$ is the Kolmogorov time in units of $T_L$ and $\mathsfbi{B}$ is a traceless tensorial Brownian motion. The first two terms in the bracket are the self-amplification and the modelled pressure Hessian, which keeps the gradient traceless, and the last term is the modelled viscous term, a linear damping. With $\beta=1$, which is the original model, the histories reproduce the negative strain skewness, the preferential alignment of vorticity with $\be_2$ and other statistics of the velocity gradient in turbulence \citep{chevillard2006lagrangian,meneveau2011lagrangian}.

The parameter $\beta$ is introduced here to control the irreversibility. It multiplies the nonlinear terms, which are the source of the skewness. For $\beta=0$, \eqref{eq:rfd} reduces to a linear equation forced by Gaussian noise, so that the gradient is a nearly Gaussian process whose statistics are nearly invariant under time reversal; increasing $\beta$ to one restores the skewness of turbulence. The model therefore allows the irreversibility to be varied continuously, with the magnitude of the gradient fixed by the rescaling described below, and it provides as many independent histories as needed at negligible cost. It is integrated with $\tau_m=0.1$ and a time step of $2\times10^{-3}T_L$; the histories are then rescaled to Kolmogorov units, in which $2\avg{\bS\boldsymbol{:}\bS}\tau_\eta^2=1$, and a uniform mean shear of rate $\dot{\gamma}$, with $\dot{\gamma}\tau_\eta=0.5$, is superposed to represent the mean shear of the buffer layer.

The second source is the velocity gradient recorded along the trajectories of 1024 fluid particles in a turbulent Kolmogorov flow without walls (Appendix~\ref{app:kolmogorov}), at Reynolds numbers $Re=1/\nu=50$ and $91$. These histories are those of a turbulent flow that satisfies the Navier--Stokes equations, and they test whether the conclusions drawn from the model hold without it.

For each window $[t_0,t_1]$ of length $T$ and each Kelvin mode, the tangent and adjoint fields are the left and right singular vectors of the propagator over the window, at $t_1$ and $t_0$ respectively, which is how Lyapunov vectors are formed from a long trajectory. Each field's wavevector is sampled isotropically at the instant at which the field begins its own integration, at $t_0$ for the tangent field and at $t_1$ for the adjoint. Each history is also used in its time-reversed form, $\bA_R(t)=-\bA(t_0+t_1-t)$, which is the reversal $\bA_R(t)=-\bA(T-t)$ of \S\ref{sec:theory_rotation} applied to the window, which is the history of the same fluid particle in the time-reversed base flow $\bU_R$.

\begin{figure}
  \centerline{\includegraphics[width=\textwidth]{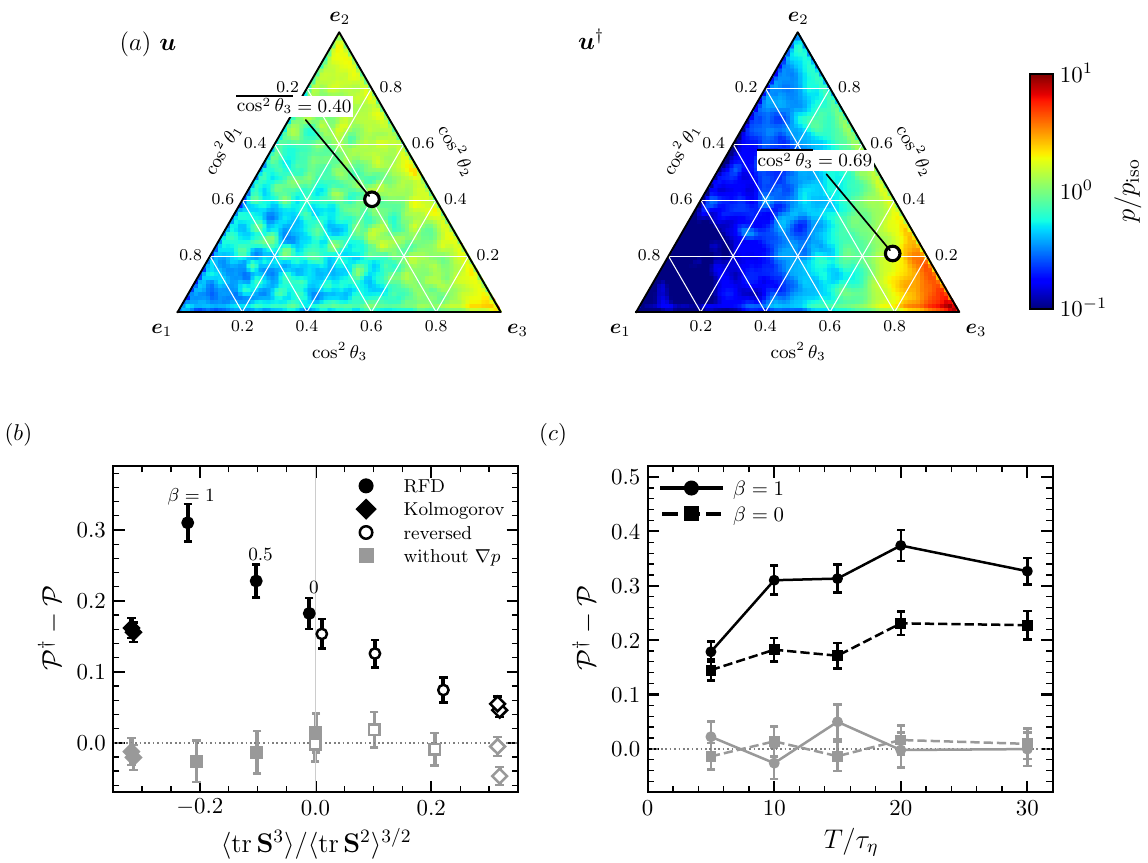}}
  \caption{Kelvin-mode experiments along turbulent gradient histories. (a) Energy-weighted orientation density of the tangent and adjoint fields for RFD histories with $\beta=1$ and $T=10\tau_\eta$, shown as in figure~\ref{fig:ternary}. (b) Difference between the production per unit energy of the adjoint, $\mathcal{P}^{\dagger}$, and that of the tangent field, $\mathcal{P}$, at $T=10\tau_\eta$, as a function of the normalized strain skewness of the history. Circles show RFD histories with $\beta=0$, $0.5$ and $1$, and diamonds show Lagrangian histories from Kolmogorov flow at $Re=50$ and $91$. Filled and open symbols denote the original and reversed histories, and black and gray symbols the modes with and without pressure. (c) $\mathcal{P}^{\dagger}-\mathcal{P}$ as a function of the window length, for RFD histories with $\beta=1$ (solid) and $\beta=0$ (dashed), with (black) and without (gray) pressure. The error bars show $\pm1$ standard error over windows.}
  \label{fig:kelvin}
\end{figure}

The Kelvin modes reproduce the asymmetry of the channel (figure~\ref{fig:kelvin}a). For windows of $T=10\tau_\eta$, the adjoint is better aligned with $\be_3$ than the tangent field for every $\beta$, with squared projections of approximately $0.65$--$0.69$ against $0.38$--$0.42$, and its production per unit energy exceeds that of the tangent field by approximately $0.18\tau_\eta^{-1}$ for $\beta=0$ and $0.31\tau_\eta^{-1}$ for $\beta=1$. Its dissipation per unit energy at the instant of observation is approximately four times that of the tangent field, as expected from the growth of its wavenumber in backward time, so that the tangent and adjoint fields grow by the same factor over the window. The difference builds up over several Kolmogorov times and saturates for $T\gtrsim10\tau_\eta$ (figure~\ref{fig:kelvin}c), which is shorter than the Lyapunov time of the buffer layer, approximately $50$ viscous units or 10 to 15 local Kolmogorov times.

The three consequences of the hypothesis are confirmed. First, without pressure, the productions of the two fields coincide to within the sampling error for every history and every window length (figure~\ref{fig:kelvin}b,c), which identifies the solenoidal constraint as the origin of the excess. Secondly, reversing the sign of the rotation, $\bW\to-\bW$ at fixed $\bS$, changes neither the alignments nor the excess production, which is $0.31\tau_\eta^{-1}$ in both cases for $\beta=1$. Thirdly, the excess production depends on the time direction of the gradient history (figure~\ref{fig:kelvin}b). It decreases monotonically as the normalized strain skewness $\avg{\mathrm{tr}\,\bS^3}/\avg{\mathrm{tr}\,\bS^2}^{3/2}$ of the history changes from the negative value of turbulence to the positive value of its time reversal. For the nearly reversible RFD histories with $\beta=0$, the excess is approximately $0.17\tau_\eta^{-1}$ in either time direction; the negative skewness of the histories with $\beta=1$ raises it to $0.31\tau_\eta^{-1}$, and their time reversals reduce it to $0.07\tau_\eta^{-1}$. The Lagrangian histories of the Kolmogorov flow give the same picture without a model: the excess production is approximately $0.16\tau_\eta^{-1}$ at both $Re=50$ and $91$, it vanishes without pressure, and the reversal reduces it to approximately $0.05\tau_\eta^{-1}$. The wavevector selection, by contrast, is the same in both time directions: in the reversed Kolmogorov histories, the adjoint still varies fastest along $\be_1$ and the tangent field along $\be_3$.

In the short-wavelength limit, the excess production therefore has a part that is present for any history, set by the solenoidal constraint and the opposite rotation of the two wavevectors, and a part that is set by the irreversibility of the history. Whether the irreversible part accounts for the excess production of the resolved fields is tested next, by reversing the base flow of the channel. One feature of the channel is not reproduced: the streamwise share of the adjoint energy is approximately one third in all Kelvin-mode cases, so the streamwise dominance of the channel adjoint requires an ingredient that the Kelvin modes lack, which is examined in \S\ref{sec:wall}.

\subsection{Reversing the turbulent arrow of time}
\label{sec:reversal}

The Kelvin modes show that the excess production depends on the time direction of the gradient history. Whether the same holds for the resolved fields of wall turbulence must be determined in the channel. We therefore compute the adjoint of the time-reversed base flow, $\bU_R(t)=-\bU(T-t)$, at $Re_\tau=180$ (R180). The test requires a second complete adjoint integration along the stored trajectory, and it is performed at the lower Reynolds number only; its wall-free counterpart, the reversal of the Kolmogorov flow in Appendix~\ref{app:kolmogorov}, tests the same elements in a flow without walls. Its adjoint field $\bud_R$ is integrated backward in the time of $\bU_R$, that is, forward in the original time. Substitution of $\bU_R$ in \eqref{eq:adjoint} shows that $\bud_R$ obeys
\begin{equation}
  \partial_t\bud_R+(\bU\bcdot\nabla)\bud_R-\bA^{T}\bud_R=-\nabla p^{\dagger}_R+\nu\nabla^2\bud_R,\qquad \nabla\bcdot\bud_R=0,
  \label{eq:adjoint_rev}
\end{equation}
in the original time $t$, where $\bA$ and $\bU$ are those of the original flow and $p^{\dagger}_R$ is the adjoint pressure of the reversed flow. This equation is well posed forward in $t$, and it differs from the tangent equation \eqref{eq:tangent} only in the base-flow coupling, $-\bA^{T}\bud_R$ in place of $\bA\bu$. It is computed with the exact discrete adjoint of \S\ref{sec:dns_setup}, supplied at each step with the negated base flow of the mirror-image step, which we verified to reproduce the adjoint applied to explicitly reversed base-flow fields to round-off. The field $\bud_R$ is analyzed in its own dynamics, with the base flow $\bU_R$: its strain frame is that of $-\bU$, so that its compressive direction is the extensional direction of $\bU$, and its energy flux is positive away from the wall in its own time.

\begin{figure}
  \centerline{\includegraphics[width=\textwidth]{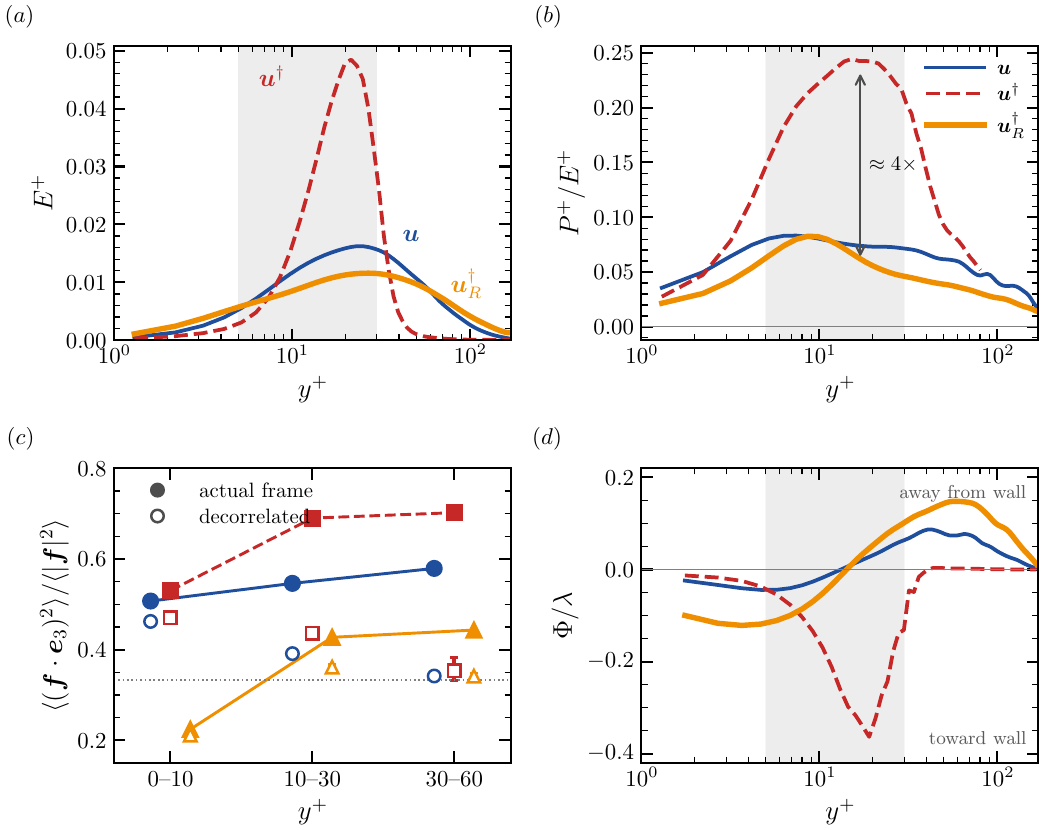}}
  \caption{Time reversal in the channel (R180). The curves show the tangent field $\bu$ (blue, solid), the adjoint $\bud$ (red, dashed), and the adjoint $\bud_R$ of the reversed base flow $\bU_R(t)=-\bU(T-t)$ (orange). The shaded band marks $5\le y^+\le30$. (a) Energy profiles in inner units. (b) Production per unit energy, computed for each field in its own dynamics. (c) $\cos^2(\bm f,\be_3)$ in three wall-normal bands, with each field's own base strain. Filled symbols use the strain frame of the same base flow, and open symbols show the mean and range over decorrelated base flows; the dotted line marks the isotropic value. (d) Total energy flux $\Phi/\lambda$, which is positive away from the wall in each field's own time.}
  \label{fig:reversal}
\end{figure}

The leading exponent of the reversed base flow is $\lambda^+_R\approx0.0096$, approximately half the exponent of the original flow, as in a Kolmogorov flow without walls (Appendix~\ref{app:kolmogorov}). Two adjoint fields of the reversed flow computed from independent initial conditions have the same exponent, and their energy profiles agree to within 1 percent for $5\le y^+\le80$; the production per unit energy of $\bud_R$ differs by at most approximately 5 percent between the two halves of the record. The wavevector selection survives the reversal: $\bud_R$ varies predominantly along its own extensional direction, with $D_1\approx0.58$ and $D_3\approx0.27$ in the buffer layer \eqref{eq:Di}. Every other element of the asymmetry, however, is lost (figure~\ref{fig:reversal}). The production per unit energy of $\bud_R$ is lower than that of the tangent field of the original flow at almost every height, and it is approximately one quarter of that of $\bud$ in the buffer layer (figure~\ref{fig:reversal}b). The dynamical alignment with the compressive direction, measured against decorrelated strain frames, is smaller than that of either field of the original flow: in the band $10<y^+<30$, the actual frame exceeds the decorrelated one by approximately $0.07$ for $\bud_R$, against $0.16$ for $\bu$ and $0.25$ for $\bud$ (figure~\ref{fig:reversal}c).

As a consequence, $\bud_R$ is not confined to the buffer layer. It is the most widely distributed of the three fields, with approximately one quarter of its energy below $y^+=30$ and two fifths above $y^+=60$, against one third and three tenths for $\bu$ and four fifths and one hundredth for $\bud$ (figure~\ref{fig:reversal}a). Its energy is no longer dominated by the streamwise component, and the spanwise component carries the largest share.

The time-reversal test thus separates the kinematic and the energetic parts of the mechanism. The wavevector selection is kinematic and survives the reversal. The excess production of the adjoint and its confinement to the buffer layer do not survive it: they require the time direction of turbulence, and not only the backward integration of the adjoint. The Kolmogorov flow behaves in the same way (Appendix~\ref{app:kolmogorov}). In both resolved flows, the reversal removes the excess production entirely, whereas the Kelvin modes along the Lagrangian histories of the same Kolmogorov flow retain a small residual (\S\ref{sec:toy_stochastic}); this residual is therefore a feature of the short-wavelength limit rather than of the gradient model.

\subsection{Wavevector selection in the channel}
\label{sec:mechanism_scales}

The wavevector selection predicts that the tangent field should vary predominantly along $\be_3$ and the adjoint predominantly along $\be_1$. The gradient anisotropy \eqref{eq:Di} of the two fields in the channel, shown in figure~\ref{fig:alignment}(c), is a mirror image. The tangent field varies predominantly along the compressive direction, with $D_3(\bu)\approx 0.5$ and $D_1(\bu)\approx 0.26$ in the buffer layer, whereas the adjoint varies predominantly along the extensional direction, with $D_1(\bud)\approx0.65$ and $D_3(\bud)\approx0.2$; $D_1(\bud)$ remains the largest component in the decorrelated strain frame of \S\ref{sec:mechanism_dns}. Since the mean shear biases $\be_1$ toward the bisector of the streamwise and wall-normal directions, an adjoint that varies rapidly along $\be_1$ is expected to be short in the streamwise direction and thin in the wall-normal direction. To test this, we decompose the energy, production and dissipation of each field into Fourier modes in $x$ and $z$ on every wall-parallel plane; the sum over modes reproduces the budgets to within 1 percent.

\begin{figure}
  \centerline{\includegraphics[width=\textwidth]{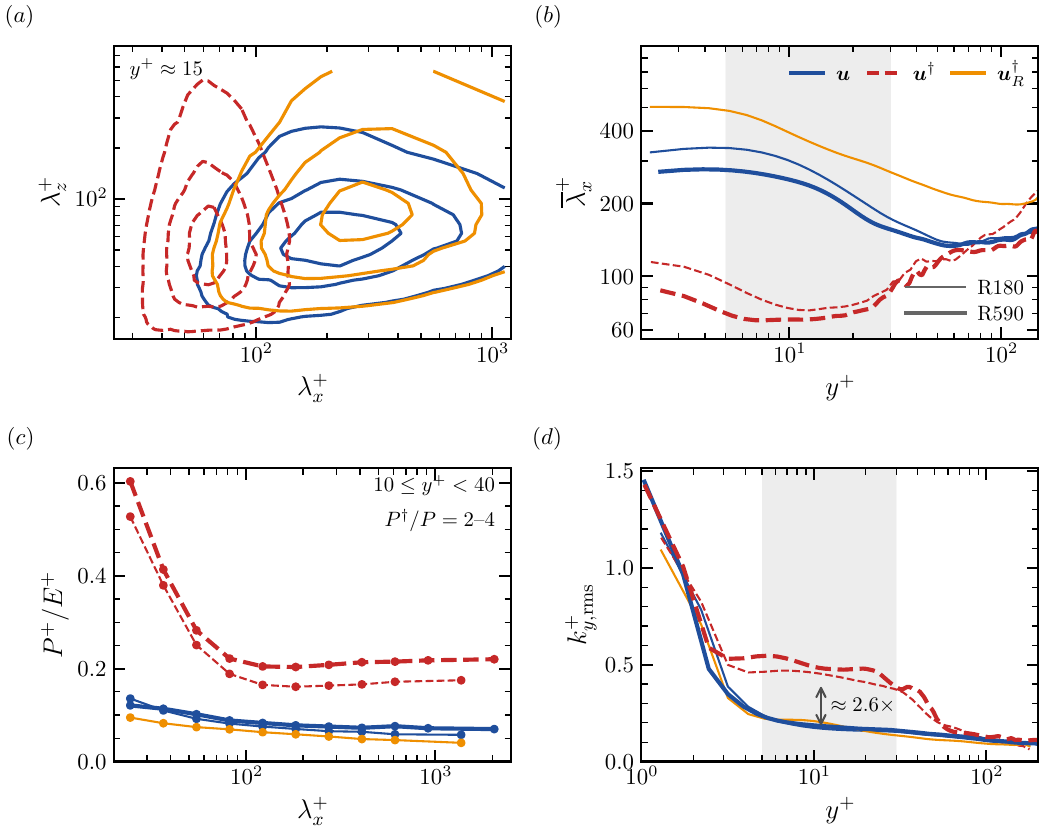}}
  \caption{Spectral analysis of the tangent ($\bu$, blue, solid), adjoint ($\bud$, red, dashed) and time-reversed adjoint ($\bud_R$, orange; \S\ref{sec:reversal}) fields, for R180 (thin lines) and R590 (thick lines). The shaded band marks $5\le y^+\le30$. (a) Premultiplied two-dimensional energy spectra at $y^+\approx15$ (R180); the contours are drawn at $0.2$, $0.5$ and $0.8$ of the maximum. (b) Energy-weighted streamwise wavelength. (c) Production per unit energy in logarithmic bins of $\lambda_x^+$, for $10\le y^+<40$. (d) Root-mean-square wall-normal wavenumber, $k_{y,\mathrm{rms}}^2=D_y/(\nu E)$, where $D_y$ is the dissipation due to wall-normal gradients.}
  \label{fig:spectra}
\end{figure}

The two fields differ in streamwise rather than spanwise scale (figure~\ref{fig:spectra}a,b). In the buffer layer, the energy-weighted streamwise wavelength of the tangent field is $\lambda_x^+\approx220$--$300$, and that of the adjoint approximately $70$, whereas the spanwise wavelengths of the tangent and adjoint fields are comparable, $\lambda_z^+\approx60$--$90$. The tangent field is therefore elongated, as are the near-wall streaks, whereas the adjoint is nearly isotropic in the wall-parallel plane. The two wavelengths approach each other above $y^+\approx50$, where the adjoint holds little energy, and they are the same at both Reynolds numbers. The adjoint spectra are resolved: the modes in the upper 10 percent of the resolved wavenumbers carry approximately 1 percent of its dissipation at $Re_\tau=180$ and $1.4$ percent at $Re_\tau=590$.

The excess production of the adjoint is not a consequence of this difference in scale. Within the buffer layer, the production per unit energy of the adjoint exceeds that of the tangent field in every bin of streamwise wavelength, by a factor of 2 to 4, from $\lambda_x^+\approx20$ to $\lambda_x^+>1000$ (figure~\ref{fig:spectra}c), and the same holds for every bin of spanwise wavelength. The excess production is therefore a property of the direction of the field, as the wavevector selection predicts, rather than of the scales that it occupies. Consistently, the adjoint of the reversed base flow (\S\ref{sec:reversal}), whose excess production is lost, falls below the tangent field in every bin of streamwise wavelength. The excess dissipation, by contrast, is due to wall-normal gradients: the wall-normal derivatives account for approximately 80 percent of the dissipation of the adjoint in the buffer layer, against one half for the tangent field, and the root-mean-square wall-normal wavenumber of the adjoint, $k_{y,\mathrm{rms}}^+\approx0.40$--$0.46$, is $2.6$--$2.8$ times that of the tangent field (figure~\ref{fig:spectra}d), whereas its streamwise and spanwise wavenumbers are larger by factors of only $1.3$--$1.5$. This ratio is the same on both grids at $Re_\tau=180$ and at $Re_\tau=590$. The thinness of the adjoint in the wall-normal direction, which sets its high dissipation, is thus the consequence of a wavevector that is turned toward the extensional direction of the mean shear. The adjoint of the reversed base flow, whose wavevector is turned toward the extensional direction of $-\bU$, is no thinner than the tangent field (figure~\ref{fig:spectra}d).

\section{Why the adjoint is confined to the buffer layer}
\label{sec:confinement}

We now return to the second question of \S\ref{sec:questions}: if the adjoint extracts more energy from the base flow at every scale, why does it occupy less of the channel? Its excess production persists, although reduced, above the buffer layer (figure~\ref{fig:alignment}b), so the answer cannot lie in the production alone. Nor can it be inferred from the Kelvin modes alone: a closure based on the Kelvin-mode rates reproduces the ordering of the tangent and adjoint fields but not the observed extent of the adjoint. The spatial energy balance must therefore be examined directly. Each field grows uniformly in time at the rate $\lambda$, so that in a statistically stationary state the plane-averaged balance \eqref{eq:budget} per unit energy reads
\begin{equation}
  \lambda = \frac{P-D}{E} + \frac{\mathcal{T}}{E},
  \label{eq:local_balance}
\end{equation}
where $P=P_m+P_f$ and $\mathcal{T}=-\mathrm{d}\Phi/\mathrm{d}y$ is the convergence of the wall-normal energy flux $\Phi$. A region where the local net growth exceeds $\lambda$ must export energy, and a region where it falls short must import it. The ratio $\Gamma=(P-D)/(\lambda E)$ therefore classifies each height as a source ($\Gamma>1$) or a sink ($\Gamma<1$) of the field. The extent of each field is set by two factors: where its sources lie, and in which direction the flux carries the energy produced there.

\subsection{A narrow region of self-sustained growth}
\label{sec:sources}

\begin{figure}
  \centerline{\includegraphics[width=\textwidth]{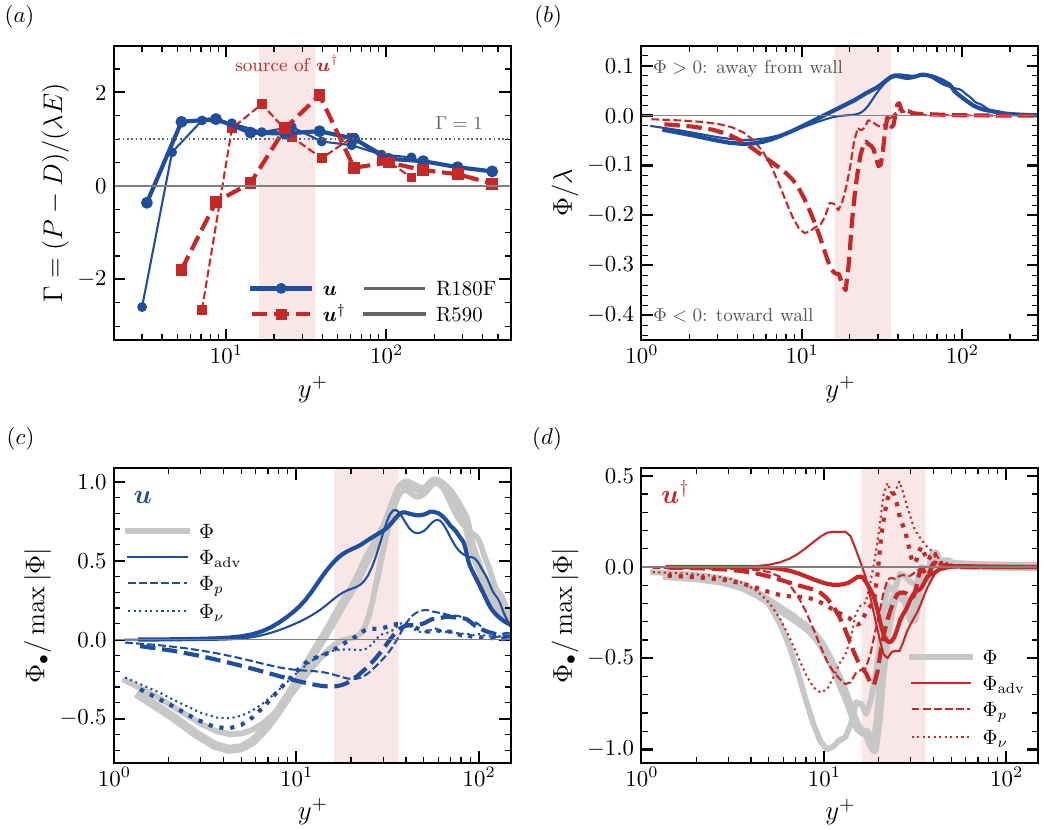}}
  \caption{Energy sources and fluxes of the tangent ($\bu$, blue, solid) and adjoint ($\bud$, red, dashed) fields, for R180F (thin lines) and R590 (thick lines). The shaded band marks $16\le y^+\le36$. (a) Local rate ratio $\Gamma=(P-D)/(\lambda E)$; the dotted line marks $\Gamma=1$. (b) Total energy flux $\Phi/\lambda$, which is positive away from the wall in each field's own time. (c,d) Advective (solid), pressure (dashed), viscous (dotted) and total (gray) contributions to the flux of the tangent (c) and adjoint (d) fields, each normalized by the maximum of $|\Phi|$ at the same Reynolds number.}
  \label{fig:confinement}
\end{figure}

The ratio $\Gamma$ is reported in figure~\ref{fig:confinement}(a). The tangent field is a weak source over a wide range of heights, with $\Gamma$ slightly above unity from $y^+\approx5$ to the lower logarithmic region, and $\Gamma$ decreases only gradually beyond. It is therefore nearly self-sustaining at every height, and a modest outward flux suffices to maintain its slowly decaying tail. The adjoint, in contrast, is a source only within a single band in the upper buffer layer, approximately $16\lesssim y^+\lesssim 36$ at $Re_\tau=180$ and $18\lesssim y^+\lesssim 49$ at $Re_\tau=590$, where $\Gamma$ approaches two. On the wall side of this band, the adjoint is net dissipative down to $y^+\approx10$, even though the fluctuating strain is largest there: the inner edge of the source is set by viscous dissipation, which is substantial for a field as thin as the adjoint. On the outer side, the adjoint is a sink, with $\Gamma\approx0.3$--$0.7$, whereas the tangent field at the same heights is close to self-sustaining. The source band of the adjoint thus follows from the mechanism of \S\ref{sec:theory}: a field whose large production is accompanied by a large dissipation can exceed the common growth rate only where the production is largest relative to the dissipation. The same conclusion is reached in a Kolmogorov flow without walls (Appendix~\ref{app:kolmogorov}).

\subsection{Wallward energy transport}
\label{sec:flux}

A narrow source region does not by itself imply confinement, since the energy produced there could still be carried into the outer flow. The wall-normal energy flux of each field, written in its own direction of time, follows from \eqref{eq:Eq} and \eqref{eq:Ea},
\begin{equation}
\begin{aligned}
  \Phi&=\avg{V'\tfrac12|\bu|^2}_{xz}+\avg{p\, u_y}_{xz}-\nu\frac{\mathrm{d}}{\mathrm{d}y}\avg{\tfrac12|\bu|^2}_{xz},\\
  \Phi^{\dagger}&=-\avg{V'\tfrac12|\bud|^2}_{xz}+\avg{p^{\dagger}\, u^{\dagger}_y}_{xz}-\nu\frac{\mathrm{d}}{\mathrm{d}y}\avg{\tfrac12|\bud|^2}_{xz},
\end{aligned}
  \label{eq:flux}
\end{equation}
where the pressures are those of the convective form of \eqref{eq:tangent} and \eqref{eq:adjoint}. The argument is based on the total flux, which, unlike its split into advective and pressure parts, does not depend on the form of the equations. The advective term has opposite signs for the tangent and adjoint fields. Both fields are carried by the base flow in physical time, but the adjoint is integrated backward, so that in its own time it is advected by $-\bU$. A positive correlation between the energy of a field and the wall-normal velocity $V'$ of the base flow therefore carries the tangent field away from the wall and the adjoint toward it. The sign of that correlation is not fixed by the equations, and it must be measured.

The total flux is reported in figure~\ref{fig:confinement}(b), normalized so that it measures the fraction of the total growth of each field that crosses a given height. Its sign is opposite for the two fields above $y^+\approx12$. The tangent field exports energy from the buffer layer to the logarithmic region, at a rate of up to approximately 8 percent of its total growth, and the same is found at both Reynolds numbers. The adjoint exports energy from its source band toward the wall, at a rate of up to approximately one quarter to one third of its total growth: the peak is approximately $0.24$ on the fine grid at $Re_\tau=180$, $0.36$ on the standard grid (figure~\ref{fig:reversal}d) and $0.35$ at $Re_\tau=590$. The sampling uncertainty of the peak, estimated from blocks of snapshots, is approximately $0.1$ at $Re_\tau=180$ and $0.2$ at $Re_\tau=590$, so that its magnitude is uncertain, whereas its sign and its position on the wall side of the source band are robust. Above $y^+\approx 40$ the flux of the adjoint is negligible. The energy produced in the source band of the adjoint is therefore dissipated on its wall side, and almost none of it escapes outward. The wallward flux does not survive the reversal of the base flow: the total flux of $\bud_R$ is directed away from the wall above $y^+\approx15$ and reaches approximately $0.15\lambda_R$ near $y^+\approx60$, which exceeds the outward flux of the tangent field (figure~\ref{fig:reversal}d).

The decomposition of the flux into its advective, pressure and viscous parts, $\Phi_{\mathrm{adv}}$, $\Phi_p$ and $\Phi_\nu$, which are the three terms of \eqref{eq:flux} in that order, is reported in figure~\ref{fig:confinement}(c,d). It shows how the flux is carried, and it is similar at the two Reynolds numbers. For the tangent field, the advective flux dominates above $y^+\approx20$ and is directed outward, because the energy of the tangent field is positively correlated with $V'$ throughout the buffer and logarithmic regions, with a correlation coefficient $\avg{V'|\bu|^2}_{xz}/(V'_{\mathrm{rms}}\avg{|\bu|^2}_{xz})$, where $V'_{\mathrm{rms}}$ is the root-mean-square of $V'$ on the plane, that increases from approximately $0.1$ at $y^+=10$ to $0.3$--$0.4$ at $y^+=60$. The adjoint shows the same positive correlation on the outer flank of its source band, $20\lesssim y^+\lesssim40$, with a coefficient of approximately $0.15$--$0.2$, and there its advective flux is directed toward the wall. On the inner flank, $y^+\lesssim15$, the energy of the adjoint is uncorrelated or weakly anti-correlated with $V'$, and its wallward transport is carried mainly by its pressure and viscous fluxes, the former being much stronger than that of the tangent field (\S\ref{sec:wall}).

\subsection{Same ejections, opposite consequences}
\label{sec:quadrant}

\begin{figure}
  \centerline{\includegraphics[width=\textwidth]{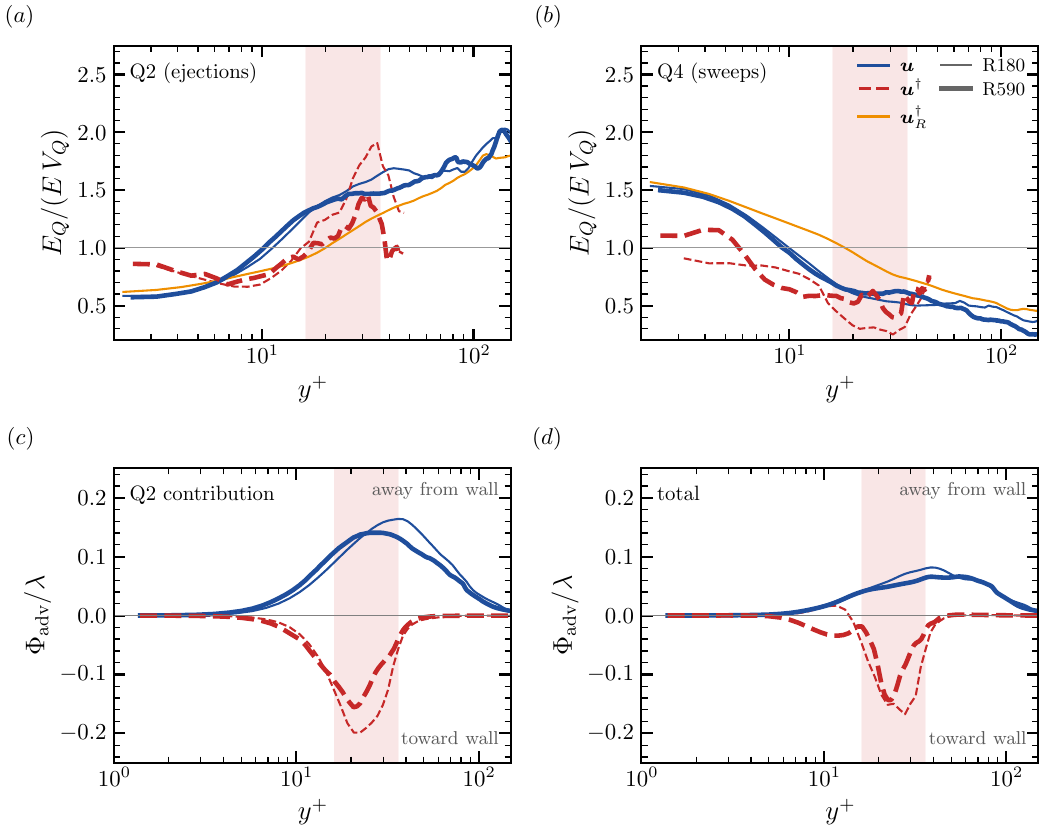}}
  \caption{Quadrant analysis, with the quadrants defined by the signs of the base-flow fluctuations $(U',V')$: Q2 denotes ejections, $U'<0$, $V'>0$, and Q4 denotes sweeps, $U'>0$, $V'<0$. The curves show the tangent field ($\bu$, blue, solid), the adjoint ($\bud$, red, dashed) and the reversed adjoint ($\bud_R$, orange) for R180 (thin lines) and R590 (thick lines); the reversed adjoint was computed at R180 only. The shaded band marks $16\le y^+\le36$. (a,b) Fraction of the energy in quadrant Q2 (a) and Q4 (b) divided by the volume fraction of that quadrant, $E_Q/(E\,V_Q)$. Planes that hold less than 2 percent of the peak energy of a field are omitted. (c) Contribution of Q2 to the advective flux $\Phi_{\mathrm{adv}}/\lambda$, and (d) the total advective flux, both positive away from the wall in each field's own time.}
  \label{fig:quadrant}
\end{figure}

In order to determine whether the two fields reside in different events of the base flow, or in the same events with opposite transport, we classify each point of the base flow by the quadrant of its streamwise and wall-normal velocity fluctuations, $(U',V')$, and evaluate the share of the energy, production and advective flux of each field in each quadrant (figure~\ref{fig:quadrant}). On each wall-parallel plane, let $V_Q$ be the fraction of the plane occupied by quadrant $Q$, and let $E_Q/E$ be the fraction of the energy of a field that resides in that quadrant. The ratio $E_Q/(E\,V_Q)$ measures the preference of the field for the quadrant: it equals one when the energy is distributed independently of the quadrant, and it exceeds one when the energy is concentrated in it. On the outer flank of the source band, $20\lesssim y^+\lesssim40$, the tangent and adjoint fields have the same preferences at both Reynolds numbers. The energy of both resides preferentially in ejections (Q2 events, $U'<0$, $V'>0$; figure~\ref{fig:quadrant}a), and both avoid sweeps (Q4 events; figure~\ref{fig:quadrant}b), the adjoint more strongly than the tangent field. The preference ratio of the tangent field for ejections is approximately $1.5$ at both Reynolds numbers; that of the adjoint reaches approximately $1.9$ at $Re_\tau=180$ and $1.5$ at $Re_\tau=590$. Between two fifths and one half of the production of each field occurs in ejections. The advective flux of both fields at these heights is therefore dominated by the ejections, but its sign differs (figure~\ref{fig:quadrant}c,d). In an ejection the base flow moves away from the wall, $V'>0$. The tangent field is advected by $+\bU$ in its own time, so the ejection carries its energy away from the wall, at a peak rate of approximately $0.16\lambda$ at $Re_\tau=180$ and $0.14\lambda$ at $Re_\tau=590$. The adjoint is advected by $-\bU$ in its own time, which is backward, so the same ejection carries its energy toward the wall, at a peak rate of approximately $0.20\lambda$ and $0.16\lambda$, respectively. These rates exceed the net advective flux of either field. The adjoint of the reversed base flow, which was computed at $Re_\tau=180$ only, shows by contrast only a weak preference for the ejections (figure~\ref{fig:quadrant}a).

These results support and refine the interpretation of \citet{wang2022observable}, who attributed the narrower support of the adjoint to the time reversal inherent in the adjoint equations, under which the roles of sweeps and ejections are interchanged. The time reversal indeed interchanges the roles of the two events, and the quadrant analysis shows how it does so: the two fields reside in the same ejections, and the backward integration reverses the direction in which these ejections transport the adjoint.

\subsection{The role of the wall and of the two pressures}
\label{sec:wall}
\label{sec:mechanism_pressure}
\label{sec:theory_pressure}

To separate the elements that require the wall from those that do not, appendix~\ref{app:kolmogorov} repeats the analysis in a Kolmogorov flow, which has a mean shear and a fluctuating strain but no wall. The local elements are reproduced (figures~\ref{fig:kolm_fields} and \ref{fig:kolmogorov}): the tangent and adjoint fields both align preferentially with the compressive direction, the adjoint more closely, with the mirror-image gradient anisotropy; the adjoint has the larger production and dissipation per unit energy and the smaller scales; it is concentrated in the planes of strong shear, where its local net growth is largest; and its excess production disappears when the base flow is reversed in time. Three features of the channel are absent: the energy fluxes of the two fields nearly coincide, so there is no wallward transport of the adjoint; the adjoint pressure is not stronger than the tangent pressure; and the adjoint is not dominated by its streamwise component.

The last two features are linked by the structure of the two pressures. The Kelvin modes of \S\ref{sec:theory_wkb} show that the adjoint pressure reacts only to the rotation of the base flow, and the same holds in a general flow. Apart from the time derivative, the left-hand side of \eqref{eq:a_lie} is the Lie bracket $[\bU,\bud]=(\bU\bcdot\nabla)\bud-(\bud\bcdot\nabla)\bU=\nabla\times(\bud\times\bU)$, whose divergence vanishes: a solenoidal field carried by a solenoidal flow remains solenoidal \citep{arnold1998topological}, so the transport of the adjoint, including its stretching, generates no pressure. Taking the divergence of \eqref{eq:tangent} and \eqref{eq:a_lie} therefore gives
\begin{equation}
\nabla^2p=-2\,\partial_iU_j\,\partial_ju_i,\qquad
\nabla^2p^{\dagger}=-\nabla\bcdot(\bud\times\bm{\Omega})=-\bm{\Omega}\bcdot(\nabla\times\bud)-\bud\bcdot\nabla^2\bU,
\label{eq:poisson_static}
\end{equation}
so that the adjoint pressure is generated only by the base vorticity. In wall turbulence, the base vorticity includes the mean spanwise vorticity $-\overline{U}_y\hat{\bm{z}}$, and the mean parts of the two sources are
\begin{equation}
\nabla^2p^{\dagger}\big|_{\mathrm{mean}}=\overline{U}_y\,\big(\partial_xu^{\dagger}_y-\partial_yu^{\dagger}_x\big)-\overline{U}_{yy}u^{\dagger}_x,\qquad
\nabla^2p\big|_{\mathrm{mean}}=-2\overline{U}_y\,\partial_xu_y.
\label{eq:rapid}
\end{equation}
The tangent source involves only streamwise derivatives of the wall-normal component, which are small for a field that is elongated in $x$. The adjoint source involves $\overline{U}_y\partial_yu^{\dagger}_x$ and $\overline{U}_{yy}u^{\dagger}_x$, which are largest for a field that is thin in $y$ and dominated by its streamwise component, and $|\overline{U}_{yy}|$ is largest in the buffer layer. An adjoint with the structure that the wavevector selection implies should therefore have a strong pressure in the buffer layer. Reconstructed from \eqref{eq:poisson_static} with the same solver for both fields, the mean squared pressure gradient per unit energy of the adjoint indeed exceeds that of the tangent field by a factor of 10 to 20 in the buffer layer. In the Kolmogorov flow, by contrast, the curvature $\overline{U}_{yy}$ is largest in the planes of zero shear, where the adjoint is weakest.

In the channel, the adjoint pressure also transfers energy from the wall-normal to the streamwise velocity component, at approximately 40 to 55 percent of the production in the buffer layer, which is in the direction of the observed streamwise dominance; the tangent pressure transfers energy in the opposite direction, as is usual in shear flows. Neither the strong pressure nor the streamwise dominance appears in the wall-free flow. This association is suggestive rather than causal, because the pressure cannot be modified independently in the resolved flows, and the split of the flux and of the componentwise transfer between pressure and advection refers to the convective form of the equations.

The resulting picture of confinement has two parts, and the time-reversal test shows that both depend on the time direction of the base flow. First, the adjoint can sustain its growth only within a band of intense fluctuating strain, because its high production is accompanied by a high dissipation; this part is local and does not require the wall. Secondly, the energy produced in that band is carried toward the wall: on the outer flank by the advection by ejections, whose effect is reversed by the backward integration, and on the inner flank by the pressure and viscous fluxes; this part requires the wall. The tangent field, which has a lower production and a lower dissipation, is nearly self-sustaining over a wider range of heights and is carried outward by ejections, which produces the exponential tail of figure~\ref{fig:profiles}. The present data do not permit a quantitative apportionment of the confinement between the two parts, since a change in either the local rate or the flux would change the profile on which the other depends.

\section{Conclusions and discussion}
\label{sec:conclusions}
\label{sec:discussion}

The forward and adjoint Lyapunov vectors of wall turbulence share the same growth rate but not the same spatial organization: the forward vector extends from the buffer layer into the logarithmic region, whereas the adjoint is confined to the buffer layer, short in the streamwise direction and thin in the wall-normal direction. We have explained this difference with a short-wavelength theory of the tangent and adjoint equations, tested in Kelvin-mode experiments in which its ingredients can be changed independently, in direct numerical simulations of channel flow, and by reversing the base flow in time.

\begin{figure}
  \centerline{\includegraphics[width=\textwidth]{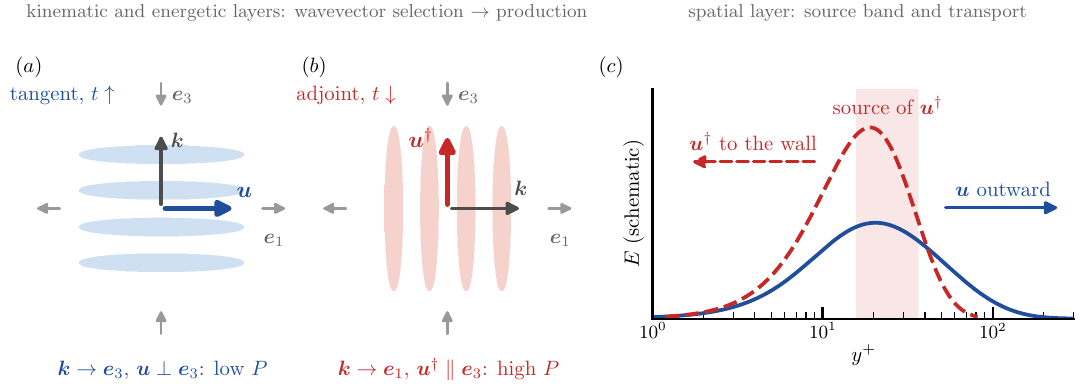}}
  \caption{Schematic of the mechanism, with its kinematic and energetic layers in (a,b) and its spatial layer in (c). In (a,b), the gray arrows show the strain frame, with compression along $\be_3$ and extension along $\be_1$, and the shaded slabs represent structures of the field, which are thin along $\bk$. (a) Tangent field $\bu$ in forward time, with $\bk$ rotated toward $\be_3$. (b) Adjoint $\bud$ in backward time, with $\bk$ rotated toward $\be_1$. (c) Schematic energy profiles of $\bu$ (blue, solid) and $\bud$ (red, dashed) with equal total energy. The shaded band marks the source band of the adjoint, and the arrows show the direction of energy transport.}
  \label{fig:schematic}
\end{figure}

The explanation has three layers, which are summarized in figure~\ref{fig:schematic}. The first is kinematic. The tangent and adjoint fields are both advected by the base flow in physical time but integrated in opposite directions, so the wavevector of the tangent field is drawn toward the compressive direction of the strain and that of the adjoint toward the extensional direction; since a solenoidal field is orthogonal to its wavevector, the tangent field is excluded from the direction of largest production and the adjoint is not. The second is energetic: in turbulence, this selection gives the adjoint a larger production per unit energy, which it balances with a larger dissipation, so that it can sustain the common growth rate only in a narrow band of intense fluctuating strain. The third is spatial: the energy produced in that band is carried toward the wall rather than into the outer flow, which confines the adjoint to the buffer layer.

Time reversal separates these layers. The wavevector selection depends only on the direction in which each field is integrated, and it survives the reversal of the base flow. Its energetic consequence, by contrast, depends on the physical time direction of turbulence: the backward integration selects the direction of the adjoint, and the irreversibility of the turbulent strain makes this direction energetically favorable. The wallward transport requires both that time direction and the wall. In this sense, the interchange of the roles of sweeps and ejections anticipated by \citet{wang2022observable} is realized through transport: the tangent and adjoint fields reside in the same ejections, which carry the tangent field away from the wall and, because of the backward integration, carry the adjoint toward it.

The results have implications for the use of adjoint fields in wall turbulence. The adjoint Lyapunov vector is the direction to which the sensitivity of any observable of the future flow converges when the observation time is far in the future. Its confinement to the buffer layer, and its inner scaling, imply that the long-time sensitivity of wall turbulence to its earlier state, and hence the information that can be recovered about that state from later measurements, resides in the near-wall cycle and does not expand in outer units as the Reynolds number increases. This is consistent with the difficulty of reconstructing the logarithmic and outer regions from wall data \citep{wang2022observable}. The tangent field, for its part, does not follow the self-similar distribution $E\propto1/y$ that would arise if the leading Lyapunov vectors were populated uniformly by attached eddies, although attached eddies may still play a role in the slower, subleading directions. More generally, incompressibility, the time direction of the turbulent base flow and the wall are the three properties that a reduced model of tangent and adjoint dynamics in wall turbulence must retain.

These findings bear directly on sensitivity analysis and data assimilation in wall turbulence. In variational estimation, the gradient of the cost function with respect to the earlier state is an adjoint field, and over assimilation windows longer than a few Lyapunov times it is dominated by the leading adjoint vector. The confinement of that vector to the buffer layer suggests that the information carried by long observation windows is focused on the near-wall cycle, which is consistent with the loss of accuracy of state estimation away from the observed region \citep{wang2021state,zaki2021limited,wang2025outer}. Its short and thin structure places the adjoint energy at small scales, which is the property that scale-aware preconditioning of the adjoint gradient is designed to counter \citep{wang2026mitigating,ke2026preconditioned,he2026statistical}. For the sensitivity of long-time statistics, ensemble-adjoint and shadowing methods must average out or remove the unstable adjoint component \citep{eyink2004ruelle,wang2014least,ni2017sensitivity}, and the present results indicate where in the channel that component is concentrated. More broadly, the domain of dependence of a measurement in wall turbulence \citep{wang2022observable,wang2025domain,zaki2025observer} is shaped at long times by the same irreversibility of the turbulent strain that confines the adjoint, which links the observability of wall turbulence to the direction of the energy cascade.

The present study has the following limitations. The Reynolds-number range is a factor of approximately three, and at $Re_\tau=590$ the streamwise grid spacing is approximately ten wall units, so the Reynolds-number trends of the adjoint should be confirmed at higher resolution and higher Reynolds number; the time-reversal test in the channel was performed at $Re_\tau=180$. In all but the smallest domain, the leading Lyapunov exponents are closely spaced and the fields do not converge to a single direction, so the vectors analyzed here are representatives of a leading unstable subspace, and the conclusions concern the statistics of that subspace. The adjoint is defined with the $L^2$ energy norm, and a different norm would redistribute its energy. The time-reversed base flow is not a solution of the Navier--Stokes equations; it reverses the strain skewness and the order of events, but it does not isolate which statistic of the irreversible base flow, beyond the sign of the skewness, sets the excess production of the adjoint. Finally, whether the adjoint pressure causes the streamwise dominance of the adjoint remains open.

\backsection[Acknowledgements]{This work used Expanse at the San Diego Supercomputer Center through allocation MCH260115 from the Advanced Cyberinfrastructure Coordination Ecosystem: Services \& Support (ACCESS) program, which is supported by U.S. National Science Foundation grants \#2138259, \#2138286, \#2138307, \#2137603 and \#2138296. Computations were also performed on the Fermi high-performance computing cluster at San Diego State University.}

\backsection[Funding]{This work was supported by the National Science Foundation under grant no.~2332057.}
\backsection[Declaration of interests]{The authors report no conflict of interest.}
\backsection[Data availability statement]{The data that support the findings of this study, including snapshots of the base flows, the forward and adjoint Lyapunov vectors and their pressures, the reduced statistics and the analysis scripts, are available from the corresponding author upon reasonable request and will be deposited in a public repository upon publication.}

\appendix
\section{Kolmogorov flow without walls}
\label{app:kolmogorov}

This appendix provides the wall-free control underlying \S\ref{sec:wall}. To test which elements of the asymmetry require the wall, we repeat the analysis in a flow that has a mean shear and a fluctuating strain field, but no wall: the Kolmogorov flow in a triply periodic box of side $2\upi$, driven by the body force $F\sin(y)\,\hat{\bm{x}}$ of amplitude $F$ in the direction $\hat{\bm{x}}$ of the streamwise coordinate. The mean velocity is approximately sinusoidal, so the planes $y=0$ and $y=\upi$ are planes of maximum mean shear and of maximum fluctuating strain, and the planes $y=\pm\upi/2$ are planes of zero mean shear. The four Reynolds numbers that were examined are $Re=1/\nu=\{25,33,50,91\}$, which correspond to Taylor-microscale Reynolds numbers between approximately 24 and 52.

The base flow is computed with a pseudo-spectral solver with $2/3$ dealiasing and a third-order Runge--Kutta scheme with an integrating factor. The tangent and adjoint equations are obtained by automatic differentiation of the complete time step, in forward and reverse mode respectively, so that, as in the channel, the adjoint is the exact transpose of the discrete tangent; the duality relation \eqref{eq:duality} holds to a relative error of $10^{-12}$, and the exponents obtained from the two fields agree to within 0.4 percent.

\begin{figure}
  \centerline{\includegraphics[width=\textwidth]{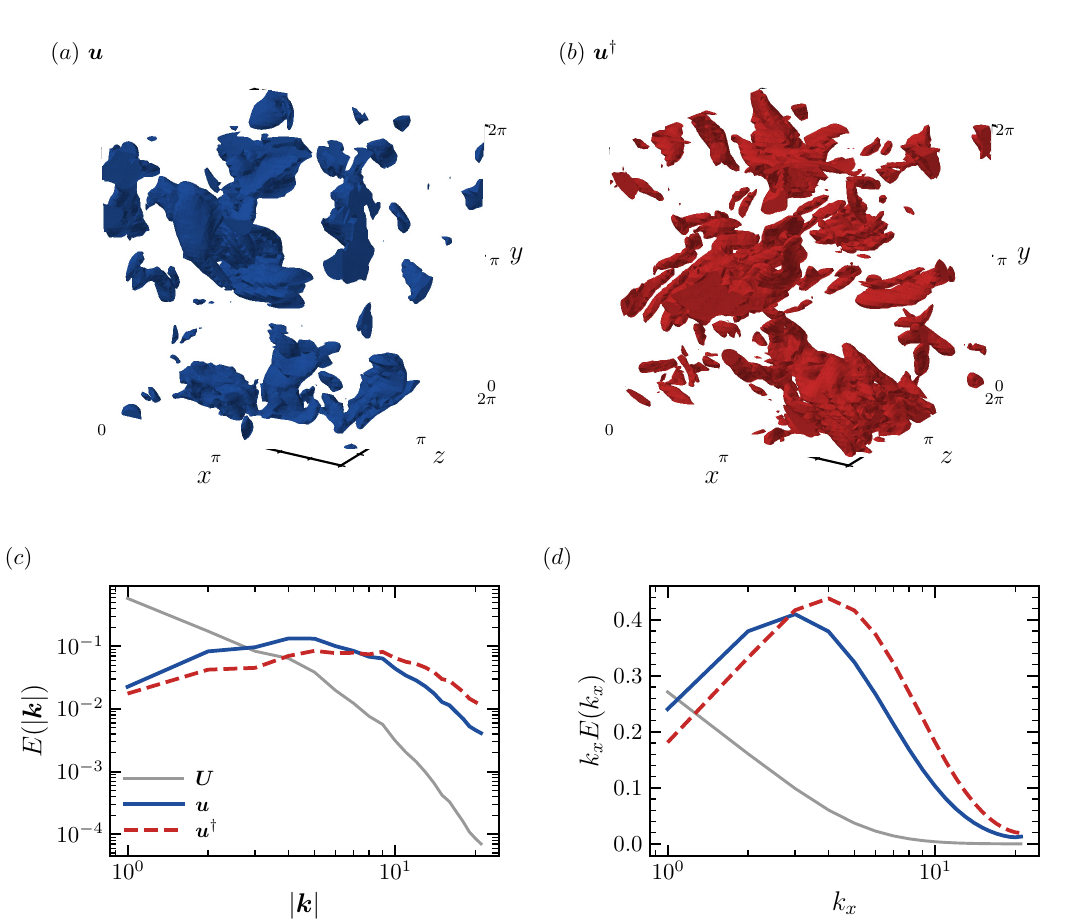}}
  \caption{Three-dimensional Kolmogorov flow at $Re=50$. (a,b) Isosurfaces of $|\bm{f}|^2$ at four times its volume mean for the tangent (a) and adjoint (b) fields at the same instant. The back and left walls are shaded by the local mean shear $|\cos y|$, with darker shading for stronger shear, and the dashed lines mark the planes of maximum shear. (c) Shell energy spectra of the base flow ($\bU$), tangent ($\bu$) and adjoint ($\bud$) fields, each normalized to unit energy. (d) Premultiplied streamwise spectra of the same fields.}
  \label{fig:kolm_fields}
\end{figure}

The two fields at one instant at $Re=50$ are shown in figure~\ref{fig:kolm_fields}(a,b). Both consist of compact, three-dimensional structures without the streamwise elongation of the near-wall streaks of the channel. The tangent field is organized in large blobs, whereas the adjoint consists of a larger number of smaller and flatter sheets. As in the channel, the adjoint is therefore the smaller-scale of the two fields (figure~\ref{fig:kolm_fields}c,d): its energy spectrum extends to higher wavenumbers, with an energy-weighted mean wavenumber of approximately $9.4$ against $6.9$ for the tangent field, and its premultiplied streamwise spectrum peaks at the streamwise wavenumber $k_x\approx4$ against $k_x\approx3$. Both fields reside at scales smaller than those of the base flow, whose energy is concentrated at the forcing wavenumber.

\begin{figure}
  \centerline{\includegraphics[width=\textwidth]{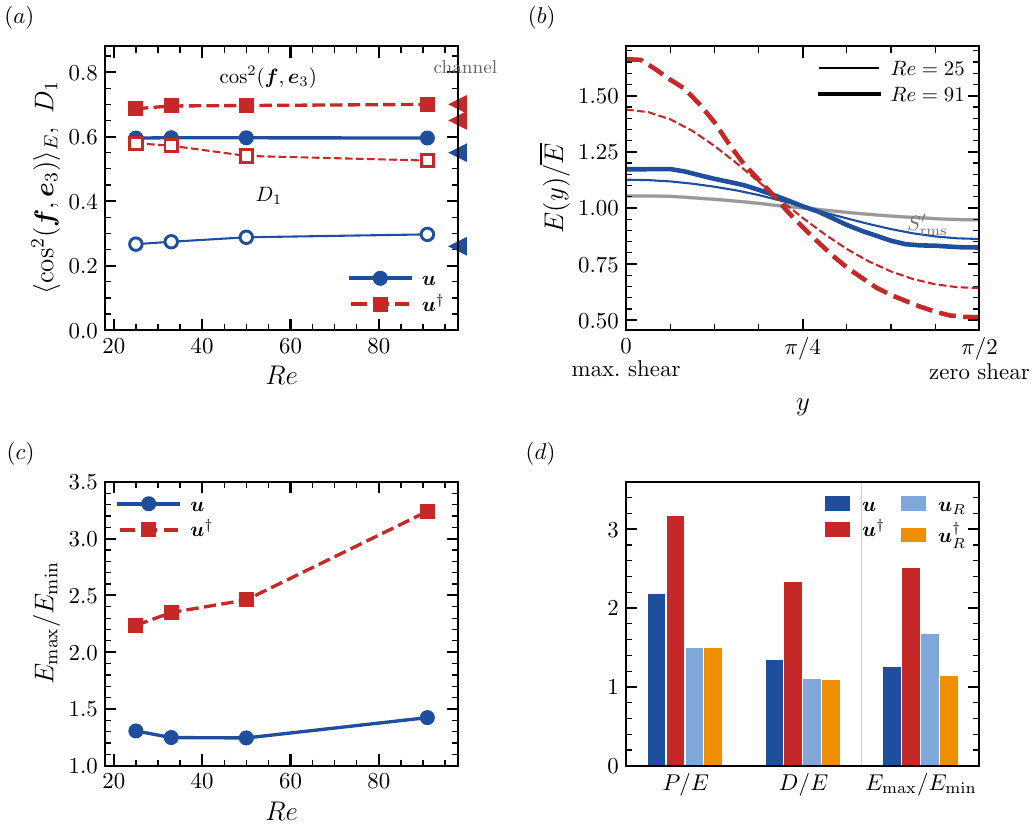}}
  \caption{Tangent ($\bu$) and adjoint ($\bud$) fields in three-dimensional Kolmogorov flow. (a) Energy-weighted $\cos^2(\bm{f},\be_3)$ (filled symbols) and gradient anisotropy $D_1$ (open symbols). The ticks at the right mark the corresponding values in the buffer layer of turbulent channel flow (R180F). (b) Energy profiles folded over the symmetries of the flow and normalized by their mean, at $Re=25$ (thin lines) and $Re=91$ (thick lines); $y=0$ is the plane of maximum shear. The gray line shows the normalized root-mean-square fluctuating strain at $Re=91$. (c) Ratio of the maximum to the minimum of the folded energy profile. (d) Production and dissipation per unit energy, and the maximum-to-minimum ratio, at $Re=50$, for $\bu$, $\bud$ and the fields of the reversed base flow $\bU_R(t)=-\bU(T-t)$ ($\bu_R$, $\bud_R$).}
  \label{fig:kolmogorov}
\end{figure}

The local elements of the mechanism are reproduced nearly quantitatively and are insensitive to the Reynolds number (figure~\ref{fig:kolmogorov}a). The tangent and adjoint fields both align preferentially with the compressive direction, and the adjoint more closely so, with $\cos^2(\bud,\be_3)\approx0.70$ against $\cos^2(\bu,\be_3)\approx0.60$; these values are commensurate with those in the buffer layer of the channel. The gradient anisotropy has the mirror-image signature predicted in \S\ref{sec:theory_selection} and observed in the channel: the adjoint varies fastest along $\be_1$, and the tangent field along $\be_3$. The adjoint again has the larger production and the larger dissipation per unit energy, by a factor of approximately $1.5$, so that the two exponents coincide (figure~\ref{fig:kolmogorov}d). This excess is smaller than in the channel, which is consistent with the weaker shear of the Kolmogorov flow relative to that in the buffer layer.

The adjoint is more concentrated than the tangent field in the planes of strong shear (figure~\ref{fig:kolmogorov}b,c). Its energy profile follows the profile of the fluctuating strain, and its contrast between the planes of maximum and zero shear is approximately twice that of the tangent field and increases with the Reynolds number. The source of the contrast is the larger variation in $y$ of both the production and the dissipation of the adjoint, which do not cancel. The energy fluxes, by contrast, are nearly identical for the tangent and adjoint fields: both carry energy away from the planes of maximum shear, mainly by advection, and the energy of both is positively correlated with the velocity component normal to these planes, by nearly the same amount. Without a wall, therefore, there is no reversal of the energy flux, and the narrower distribution of the adjoint follows entirely from its local balance between production and dissipation.

The role of the time direction of the base flow can be tested directly in this flow (figure~\ref{fig:kolmogorov}d). We compute the tangent and adjoint fields of the time-reversed base flow, $\bU_R(t)=-\bU(T-t)$, along the stored trajectory. As in the channel (\S\ref{sec:reversal}), this field is not a solution of the Navier--Stokes equations, but it has the same instantaneous strain magnitudes, the opposite strain skewness and the reversed order of events. Its tangent and adjoint fields satisfy the duality relation, and their common exponent is approximately half that of the original flow. The wavevector selection is unchanged: the adjoint of the reversed flow varies fastest along $\be_1$ and its tangent field along $\be_3$. The excess production of the adjoint, however, disappears. The two fields of the reversed flow have equal production and equal dissipation per unit energy, and the adjoint is no longer the more concentrated field in the planes of strong shear. This is a stronger dependence on the time direction than in the Kelvin-mode experiments, where the reversed histories, including the Lagrangian histories of this flow, retain a residual excess production (\S\ref{sec:toy_stochastic}).

Two features of the adjoint in the channel are absent in the Kolmogorov flow. First, the adjoint pressure gradient is not larger than the tangent one; its mean square per unit energy is smaller. Secondly, the adjoint is not dominated by its streamwise component, and its energy is shared among the components nearly as evenly as that of the tangent field. Both observations indicate that the strong adjoint pressure and the streamwise dominance in the channel are tied to the near-wall mean profile. In the Kolmogorov flow, the curvature $\overline{U}_{yy}$ that enters the mean source \eqref{eq:rapid} is largest in the planes of zero shear, where the adjoint is weakest, whereas in the channel it is largest in the buffer layer, where the adjoint resides. The wavevector selection, which is fully active in the Kolmogorov flow, therefore does not by itself produce the streamwise dominance.

\bibliographystyle{jfm}
\bibliography{references}

\end{document}